\documentclass[11pt]{article}

\usepackage[a4paper,margin=2.6cm]{geometry}
\usepackage[T1]{fontenc}
\usepackage[utf8]{inputenc}
\usepackage{lmodern}
\usepackage{amsmath,amssymb,amsthm,mathtools}
\usepackage{bm}
\usepackage{microtype}
\usepackage{hyperref}
\usepackage{enumitem}
\usepackage{graphicx}
\usepackage[font=small, labelfont=bf]{caption}
\usepackage{subcaption}
\usepackage{float}
\usepackage{tikz}

\graphicspath{{./}{figures/}}

\newtheorem{theorem}{Theorem}[section]
\newtheorem{proposition}[theorem]{Proposition}
\newtheorem{corollary}[theorem]{Corollary}
\newtheorem{remark}[theorem]{Remark}

\newcommand{\Z}{\mathbb{Z}}

\newcommand{\supp}{\operatorname{supp}}
\newcommand{\ii}{\mathrm{i}}

\newcommand{\Wtrain}{\mathcal{W}}

\title{\textbf{Legendre--Bessel Fourier Analysis \\ and \\ Discrete Translation Symmetry}}
\author{
E. Celeghini$^{1,2}$, M. Gadella$^{2}$, M. A. del Olmo$^{2}$\\[1ex]
\small $^{1}$Dipartimento di Fisica, Universit\`a di Firenze and INFN--Sezione di Firenze,\\
\small I-50019 Sesto Fiorentino, Firenze, Italy\\
\small $^{2}$Departamento de F\'isica Te\'orica, At\'omica y \'Optica and IMUVA,\\
\small Universidad de Valladolid, 47011 Valladolid, Spain
}

\date{\today}

\begin{document}
\maketitle

\begin{abstract}We develop a unified Fourier and symmetry framework for finite and infinite
phase-weighted trains generated by compactly supported functions. For a
finite train with spacing $T>0$ between consecutive translated copies,
the Fourier transform factorizes into the transform of the elementary
function and a shifted Dirichlet factor, while the normalized spectral
intensity is modulated by the corresponding Fej\'er kernel.
Specializing to the normalized Legendre basis on an interval $[a,b]$, we
introduce compactly supported Legendre modes (CSLMs), whose Fourier
transforms are given exactly by spherical Bessel functions $j_n(z)$. The
finite trains satisfy the discrete translation-character relation up to two
explicit boundary terms, which recede to opposite infinities as the number
of translated copies increases. In the infinite-train limit, exact
translation symmetry restricts the Fourier spectrum to the shifted
reciprocal lattice $\{p_r=(2\pi r+\phi)/T\}_{r\in\mathbb Z}$,
while the elementary Legendre--Bessel function determines the corresponding
spectral amplitudes. At the amplitude and normalized-intensity levels, the
Dirichlet and Fej\'er kernels, respectively, converge distributionally
to the same shifted reciprocal Dirac comb.
The construction extends to arbitrary functions in $L^2([a,b])$ through
their Legendre expansions. In the adjacent-profile cases $T=b-a$ and
$\phi=0$, the sampled values $\sqrt{2n+1}(-\ii)^n \,j_n(\pi r)$ are the matrix elements of the unitary
change of basis between the normalized Legendre and centered Fourier bases
of $L^2([a,b])$. The resulting framework connects compact support,
Legendre--Bessel Fourier analysis, finite-train interference, discrete
translation symmetry, reciprocal-lattice sampling, and spectral design
within a single construction.
\end{abstract}



\section{Introduction}\label{sec:intro}
Fourier transforms and Fourier series describe two complementary spectral
settings. For~functions on the real line, the~Fourier transform is
parameterized by a continuous spectral variable, whereas periodic
functions are represented by discrete Fourier harmonics. A~natural bridge
between these two settings is obtained by starting from a compactly
supported function, forming a finite train of translated copies, and~then
passing to an infinite train. In~Fourier space, this procedure
connects the continuous spectrum of the elementary function with a discrete
reciprocal-lattice~structure.

The same construction has a direct symmetry interpretation. A~nonzero
compactly supported function cannot possess a nontrivial exact translation
symmetry, and~a finite train fails to satisfy such a symmetry because of
its endpoints. For~an infinite phase-weighted train, by~contrast,
translation by one lattice spacing acts through a one-dimensional unitary
character of the discrete translation group. If~successive copies differ
by a constant phase increment $\phi$, translation by the spacing $T$
multiplies the train by $e^{\ii\phi}$. Fourier duality then restricts the
spectral support to the shifted reciprocal lattice $\{p_r=\frac{2\pi r+\phi}{T}\}_{r\in\mathbb Z}$.
The same reciprocal structure may therefore be obtained either as the
distributional limit of finite trains or directly from discrete
translation~symmetry.

This work continues a line of investigation in which 
bases of special functions, Fourier analysis, discrete and continuous representations, 
and~symmetry transformations are treated within a common Hilbert space
framework, together with suitable extensions such as rigged Hilbert
spaces or Gelfand triplets. Previous constructions based on Hermite and
related functions were developed in
Refs.~\cite{Celeghini2018,Celeghini2021Fourier, Celeghini2021HW,Celeghini2022}. 
In particular, the~relation between
continuous and discrete bases under Fourier transformation was emphasized
in Ref.~\cite{Celeghini2021Fourier}, while translations, dilations,
reflections, and~their Fourier behavior were studied in
Ref.~\cite{Celeghini2021HW}. For~Legendre polynomials, our recent work
~\cite{Celeghini2024} introduced normalized Legendre bases on arbitrary
intervals $[a,b]$ and examined their role in discrete and continuous
representations. We retain that notation~here.

The elementary objects considered in the present paper are the normalized
Legendre functions $W_n^{a,b}$ on $[a,b]$ and their extensions by zero to
$\mathbb R$, denoted by $\mathbb{W}_n^{a,b}$ and referred to as
compactly supported Legendre modes (CSLMs). Their Fourier transforms
are given exactly by spherical Bessel functions. When a CSLM is repeated
in a finite phase-weighted train, its Fourier transform is multiplied by a
shifted Dirichlet factor, while the corresponding normalized spectral
intensity is modulated by a Fej\'er kernel. In~the infinite-train limit,
the corresponding Dirichlet and Fej\'er factors converge, in~the sense of
tempered distributions, to~the same
shifted reciprocal Dirac comb. This provides an explicit link between
compact support, Legendre polynomials, spherical Bessel functions,
finite-train interference, and~discrete translation~symmetry.

The parameters entering the construction have distinct roles. The~width
$\ell=b-a$ sets the spectral scale of the elementary CSLM, while the translation
spacing $T>0$ determines the reciprocal-lattice spacing $2\pi/T$. 
The~Legendre degree $n$ determines the spherical Bessel function of the
elementary mode, the~number $2m+1$ of translated copies controls the
finite size narrowing of the interference peaks, and~the phase increment
$\phi$ produces the uniform reciprocal-lattice shift $\phi/T$. The~case
$T=\ell$ is distinguished because the supporting intervals of neighboring
profiles are then adjacent; for $\phi=0$, the~corresponding infinite train
coincides almost everywhere with the periodic extension of a single
Legendre~profile.

The construction is not restricted to individual CSLMs. Since the
normalized Legendre functions form a complete orthonormal basis of
$L^2([a,b])$, every $f\in L^2([a,b])$ admits a Legendre expansion. 
After~extension by zero to the real line, its Fourier transform becomes a
superposition of spherical Bessel functions, while the translation factor
is unchanged. This produces a natural separation between local function
structure and global translation geometry: the Legendre coefficients
control the spectral weights, whereas $T$ and $\phi$ determine the
reciprocal lattice. For~truncated Legendre expansions, the~same separation
leads to a finite-dimensional spectral design problem in which selected
reciprocal-lattice amplitudes can be constrained through linear conditions
on the Legendre~coefficients.

A further structure appears in the adjacent-profile case $T=\ell,\;\phi=0.$
The reciprocal-lattice points then coincide with the natural
Fourier series lattice of $[a,b]$. With~respect to the normalized Legendre
basis and the centered Fourier basis, the~change of basis \mbox{coefficients are}
\[
U_{rn}=\sqrt{2n+1}\,(-\ii)^n\,j_n(\pi r).
\]
The resulting matrix is unitary. Its column and row orthogonality
relations yield two discrete spherical Bessel identities and provide a
common Hilbert space interpretation of Legendre--Fourier sampling,
Parseval-type relations, and~the corresponding 
orthogonality structure. The~identities themselves are classical; their
role here is to reveal the unitary change of basis structure underlying
the present~construction.

The individual analytical ingredients used in this work are well known.
Finite Fourier transforms and Fourier coefficients of Legendre and other
classical orthogonal polynomials have been studied in
Refs.~\cite{Greene2008,FokasIserlesSmitheman2015,
DixitJiuMollVignat2015}, while a sampling-theorem formulation of the
Fourier--Legendre transform was developed in
Ref.~\cite{KuwataKawaguchi2020}. Standard properties of the Dirichlet and
Fej\'er kernels may be found in Refs.~\cite{SteinShakarchi,Zygmund}, 
and~the distributional Poisson summation formula provides the passage to the
reciprocal Dirac comb~\cite{Lighthill1958}. Accordingly, no claim of
novelty is made here for the Fourier transform of Legendre polynomials,
the individual spherical-Bessel identities, the~Dirichlet and Fej\'er
kernels, or~the Poisson summation formula considered~separately.

More specifically, Ref.~\cite{Celeghini2024} develops normalized Legendre
bases within the framework of continuous and discrete representations
and Gel'fand triplets, but~does not consider finite or infinite
phase-weighted translation trains. Ref.~\cite{DixitJiuMollVignat2015}
studies finite Fourier transforms of classical polynomials and related
Bessel-function identities, which provide analytical ingredients used
below. Ref.~\cite{KuwataKawaguchi2020} develops a sampling-theorem
formulation of the Fourier--Legendre~transform.

The specific contribution of the present work lies in establishing a unified Fourier and translation-symmetry framework 
in which finite phase-weighted repetition, Dirichlet-Fej\'er modulation, the~boundary symmetry defect of finite trains, 
the translation character of the associated infinite train, and~the emergence of a shifted reciprocal lattice appear as 
successive manifestations of the same underlying~structure.

In particular, the~reciprocal-lattice points $\, p_r=({2\pi r+\phi})/{T}\,$ 
are obtained both from the distributional infinite-train limit and
directly from the translation-character relation. In~contrast with the
sampling-theorem viewpoint of Ref.~\cite{KuwataKawaguchi2020}, 
the~discrete sampling points in the present construction are selected by the
translation symmetry; the Legendre--Bessel Fourier profile is then
sampled at those symmetry-selected~points.

The same construction is subsequently extended from individual CSLMs to
arbitrary compactly supported functions, where it leads to a
finite-dimensional spectral-design problem and, in~the adjacent-profile
case, to~a unitary interpretation of the Legendre-Fourier change of
basis. The~novelty claimed here therefore concerns the integration of
these classical ingredients within this common Fourier and
translation-symmetry framework and the structural relations made explicit
by that construction.

The framework also admits several physical interpretations. In~the time
domain, it provides an analytically tractable model for coherent pulse
trains and frequency-comb-like spectra
~\cite{Udem2002,CundiffYe2003}. In~spatial settings, the~same
factorization takes the form of a single-element diffraction or radiation function multiplied by the
interference factor of a coherent array. The~translation-character relation also has the kinematic form of a
Bloch--Floquet condition \cite{Kuchment1993}, while the finite-train factorization parallels
the separation between an elementary-cell form factor and a finite-lattice
interference factor in crystalline diffraction. These analogies concern
the Fourier and translation structure itself and do not require a
specific underlying dynamical~model.

The paper is organized as follows.
Section~\ref{sec:finiterepetition} establishes the Fourier convention and
the generic finite-repetition factorization together with its
Dirichlet-Fej\'er structure.
Section~\ref{sec:CSLM} introduces the normalized Legendre basis, the~CSLMs,
and their Legendre--Bessel Fourier transform.
Section~\ref{sec:finiteCSLMtrain} develops finite phase-weighted CSLM
trains, derives the finite-train Fourier factorization, analyzes the reciprocal-lattice peak
structure, and~studies the distributional infinite-train limit.
Section~\ref{sec:symmetry} gives the symmetry interpretation in terms of
discrete translation characters, derives the finite-train boundary
symmetry defect, and~obtains the reciprocal-lattice selection rule directly
from translation symmetry.
Section~\ref{sec:discreteBessel} examines the adjacent-profile case
$T=\ell$ and the resulting discrete spherical Bessel sampling relations.
Section~\ref{sec:generalfunctions} extends the framework to arbitrary
compactly supported functions, develops the spectral-design formulation,
identifies the unitary Legendre--Fourier change of basis, and~discusses
physical interpretations.
Section~\ref{sec:discussion} summarizes the structural
consequences of the construction and the main conclusions. 
Finally, an~Appendix~\ref{app:poly-Bessel} provides the explicit expressions for the 
polynomials appearing in the polynomial--trigonometric representation of the spherical Bessel~functions.


\section{Fourier Transform and Finite~Repetition}
\label{sec:finiterepetition}

Throughout this paper, we use the unitary Fourier transform
\begin{equation}
\widehat f(p)=\mathcal F[f](p):=\frac{1}{\sqrt{2\pi}}
\int_{\mathbb R} f(x)e^{-\ii px}\,dx,
\label{FT}
\end{equation}
with the corresponding inverse transform
\begin{equation}
f(x)=\frac{1}{\sqrt{2\pi}}\int_{\mathbb R}\widehat f(p)e^{\ii px}\,dp,
\label{IFT}
\end{equation}
whenever the Fourier inversion theorem applies. According to~Plancherel's theorem, the~same convention defines 
the corresponding unitary extension of \(\mathcal F\) to \(L^2(\mathbb R)\).

A function $f:\mathbb R\to\mathbb C$ is said to have compact support if
it vanishes outside a bounded interval. Equivalently,
\begin{equation}
\supp f:=\overline{\{x\in\mathbb R:f(x)\neq0\}}
\end{equation}
is a compact subset of $\mathbb R$.

Let $f\in L^1(\mathbb R)$ be compactly supported. For~$m\in\mathbb N\cup\{0\}\equiv \mathbb N_0$ and $T>0$, we define the finite repetition operator by
\begin{equation}
(\mathcal P_{m,T}f)(x):=\sum_{k=-m}^{m} f(x-kT).
\label{finiterepetition}
\end{equation}
Thus, $\mathcal P_{m,T}f$ consists of $2m+1$ translated copies of the
elementary function $f$, with~neighboring copies shifted by the constant
distance $T$.

\begin{proposition}[Finite repetition in Fourier space]
\label{prop:finiterepetition}
For every compactly supported $f\in L^1(\mathbb R)$,
\begin{equation}
\widehat{\mathcal P_{m,T}f}(p)=D_{m,T}(p)\widehat f(p),
\label{finiterepetitionFT}
\end{equation}
where
\begin{equation}
D_{m,T}(p):=\sum_{k=-m}^{m}e^{-\ii kTp}
=\frac{\sin\,\left((2m+1)Tp/2\right)}{\sin(Tp/2)}.
\label{Dirichletquotient}
\end{equation}
At the points $p={2\pi r}/{T}, \;  r\in\mathbb Z$,
the quotient in Equation~\eqref{Dirichletquotient} is understood by
continuity and takes the value $2m+1$.
\end{proposition}

\begin{proof}
For each $k$, the~translation property of the Fourier transform gives
\[
\mathcal F[f(\,x-kT)](p)=e^{-\ii kTp}\widehat f(p).
\]
Summing over $k=-m,\ldots,m$ yields 
Equation~\eqref{finiterepetitionFT}, while evaluation of the finite
geometric sum gives 
Equation~\eqref{Dirichletquotient}.
\end{proof}

Equation~\eqref{finiterepetitionFT} separates two distinct
contributions to the Fourier spectrum of the finite repetition. 
The~factor $\widehat f(p)$ contains the spectral information associated with
the elementary function, whereas $D_{m,T}(p)$ describes the interference
generated by the $2m+1$ translated copies. Thus, the~elementary function
determines the single function spectrum, while the parameters
$m$ and $T$ determine the modulation associated with its finite
repetition.

With the standard convention for the Dirichlet kernel,
\begin{equation}
D_m(x)=\sum_{k=-m}^{m}e^{-\ii kx}
=\frac{\sin\,\left((2m+1)x/2\right)}{\sin(x/2)},
\label{standardDirichlet}
\end{equation}
one has
\begin{equation}
D_{m,T}(p)=D_m(Tp).
\label{scaledDirichlet}
\end{equation}
Hence $D_{m,T}$ is the standard Dirichlet kernel evaluated at the
rescaled variable $Tp$ and is periodic in $p$ with period $2\pi/T$
\cite{SteinShakarchi,Zygmund}.

At the intensity level, it is convenient to introduce the normalized
squared \linebreak \mbox{Dirichlet factor}
\begin{equation}
F_{m,T}(p):=\frac{1}{2m+1}|D_{m,T}(p)|^2
=\frac{1}{2m+1}\left[\frac{\sin\,\left((2m+1)Tp/2\right)}{\sin(Tp/2)}\right]^2.
\label{Fejer}
\end{equation}
\textls[-25]{This is the Fej\'er kernel of index $2m$, evaluated at the rescaled
argument $Tp$ \cite{SteinShakarchi,Zygmund}. Equivalently,}
\begin{equation}
F_{m,T}(p)=\sum_{q=-2m}^{2m}\left(1-\frac{|q|}{2m+1}\right)\,e^{-\ii qTp}.
\label{FejerFourierseries}
\end{equation}
In particular, $F_{m,T}(p)\geq0$ and
\[
F_{m,T}\!\left(\frac{2\pi r}{T}\right)=2m+1,\qquad r\in\mathbb Z.
\]
Consequently,
\begin{equation}
\frac{1}{2m+1}\left|\widehat{\mathcal P_{m,T}f}(p)\right|^2
=|\widehat f(p)|^2F_{m,T}(p).
\label{normalizedintensitygeneric}
\end{equation}
Thus, $|\widehat f(p)|^2$ gives the spectral-intensity function of the
elementary function, whereas the Fej\'er factor describes the
interference pattern generated by the finite~repetition.

\begin{remark}
Suppose that $f$ is supported in an interval $[a,b]$ of width
$\ell=b-a$. The~relative values of $T$ and $\ell$ distinguish three
geometric configurations of the translated supporting intervals. For~$T=\ell$, consecutive intervals are adjacent; for $T>\ell$, they are
separated; and for $0<T<\ell$, neighboring intervals overlap. The~Fourier factorization in Equation~\eqref{finiterepetitionFT} remains
valid in all \mbox{three cases.}
\end{remark}


\section{Normalized Legendre Basis and Compactly Supported Legendre~Modes}
\label{sec:CSLM}
\unskip

\subsection{Compactly Supported Legendre Modes and Their Fourier~Transform}
\label{subsec:CSLMFourier}

Let $a<b$, and~introduce the interval width $\ell:=b-a$, and~center $c:=({a+b})/{2}$.
Following the notation of Ref.~\cite{Celeghini2024}, we consider the
normalized Legendre basis on $[a,b]$,
\begin{equation}
W_n^{a,b}(x):=\sqrt{\frac{2n+1}{b-a}}\,
P_n\!\left(\frac{2x-a-b}{b-a}\right),\qquad
x\in[a,b], \qquad n=0,1,2,\ldots,
\label{Wab}
\end{equation}
where $P_n$ denotes the Legendre polynomial of degree $n$. In~terms of
$\ell$ and $c$, \linebreak \mbox{Equation~\eqref{Wab} becomes}
\begin{equation}
W_n^{a,b}(x)=\sqrt{\frac{2n+1}{\ell}}\,
P_n\!\left(\frac{2(x-c)}{\ell}\right).
\label{Wabell}
\end{equation}
The family $\{W_n^{a,b}\}_{n\geq0}$ forms an orthonormal basis of
$L^2([a,b])$:
\begin{equation}
\int_a^b W_n^{a,b}(x)W_m^{a,b}(x)\,dx=\delta_{nm}.
\label{Worthonormality}
\end{equation}

We denote by $\mathbb{W}_n^{a,b}$ the extension of $W_n^{a,b}$ by zero
to the whole real line:
\begin{equation}
\mathbb{W}_n^{a,b}(x)=\begin{cases}
W_n^{a,b}(x), & x\in[a,b],\\[1mm] 0, & x\notin[a,b].
\end{cases}
\label{Wbbdefinition}
\end{equation}
We shall refer to $\mathbb{W}_n^{a,b}$ as a
\emph{compactly supported Legendre mode} (CSLM).

The zero extension preserves the $L^2$ norm. Hence the family
$\{\mathbb{W}_n^{a,b}\}_{n\geq0}$ is orthonormal in $L^2(\mathbb R)$:
\begin{equation}
\int_{\mathbb R}\mathbb{W}_n^{a,b}(x)\mathbb{W}_m^{a,b}(x)\,dx=\delta_{nm},
\label{Wbborthonormality}
\end{equation}
and  $\,\supp\mathbb{W}_n^{a,b}=[a,b].\,$ 
Notice that these functions form an orthonormal basis of the closed
subspace of $L^2(\mathbb R)$ consisting of functions supported in
$[a,b]$, rather than of the whole space $L^2(\mathbb R)$.

The Legendre parity relation $P_n(-y)=(-1)^nP_n(y)$
implies a corresponding parity property with respect to the center $c$:
\begin{equation}
\mathbb{W}_n^{a,b}(c-\xi)=(-1)^n\mathbb{W}_n^{a,b}(c+\xi),
\qquad \xi\in\mathbb R.
\label{Wbbparity}
\end{equation}
Thus $\mathbb{W}_n^{a,b}$ is symmetric about $x=c$ for even $n$ and
antisymmetric about $x=c$ for odd $n$.

The Fourier transform of a CSLM follows from the classical finite Fourier
transform of the Legendre polynomial,
\begin{equation}
\int_{-1}^{1}P_n(y)e^{-\ii qy}\,dy=2(-\ii)^n j_n(q),
\label{LegendreBessel}
\end{equation}
where $j_n$ denotes the spherical Bessel function of the first kind; see,
for example, Refs.~\cite{NISTDLMF,DixitJiuMollVignat2015}.

The Fourier analysis of Legendre and related classical orthogonal
polynomials is well established. Greene~\cite{Greene2008} discusses
Fourier coefficients of classical orthogonal polynomials, while Fokas,
Iserles and Smitheman~\cite{FokasIserlesSmitheman2015} use the explicit
Fourier transform of Legendre polynomials in the analysis of
boundary-value problems. Related approaches based on finite Fourier
transforms and sampling are developed in Refs.~\cite{DixitJiuMollVignat2015,KuwataKawaguchi2020}.
Accordingly, Equation~\eqref{LegendreBessel} is used here as a classical
ingredient of the present~construction.

\begin{theorem}[Legendre--Bessel Fourier transform]
\label{thm:LegendreBessel}
For every CSLM $\mathbb{W}_n^{a,b}$,
\begin{equation}
\widehat{\mathbb{W}_n^{a,b}}(p)=\sqrt{\frac{(2n+1)\ell}{2\pi}}\,
e^{-\ii cp}\,(-\ii)^n\,j_n\!\left(\frac{\ell p}{2}\right).
\label{FTWbb}
\end{equation}
\end{theorem}

\begin{proof}
Using Equation~\eqref{Wabell}, one has
\begin{align}
\widehat{\mathbb{W}_n^{a,b}}(p)
&=\frac{1}{\sqrt{2\pi}}\sqrt{\frac{2n+1}{\ell}}
\int_{c-\ell/2}^{c+\ell/2} P_n\!\left(\frac{2(x-c)}{\ell}\right) e^{-\ii px}\,dx.
\end{align}
Introducing the change of variable
\[
y=\frac{2(x-c)}{\ell},\qquad
x=c+\frac{\ell }{2}\, y,\qquad
dx=\frac{\ell}{2}\,dy,
\]
we get
\begin{equation}
\widehat{\mathbb{W}_n^{a,b}}(p)=\sqrt{\frac{(2n+1)\ell}{8\pi}}\,
e^{-\ii cp}\int_{-1}^{1}P_n(y)e^{-\ii(\ell p/2)y}\,dy.
\end{equation}
Applying Equation~\eqref{LegendreBessel} with $q=\ell p/2$, we obtain
Equation~\eqref{FTWbb}.
\end{proof}

Taking the modulus squared of Equation~\eqref{FTWbb} we have
\begin{equation}
\left|
\widehat{\mathbb{W}_n^{a,b}}(p) \right|^2=
\frac{(2n+1)\ell}{2\pi}\, j_n^2\!\left(\frac{\ell p}{2}\right).
\label{singleCSLMintensity}
\end{equation}
The center $c$ of the supporting interval therefore contributes only the
phase factor $e^{-\ii cp}$ and does not affect the spectral intensity.
The interval width $\ell$ fixes the spectral scale, whereas the Legendre
degree $n$ determines the order and hence the shape of the corresponding
spherical Bessel intensity~function.

\begin{figure}[H]
{\includegraphics[width=0.48\textwidth]{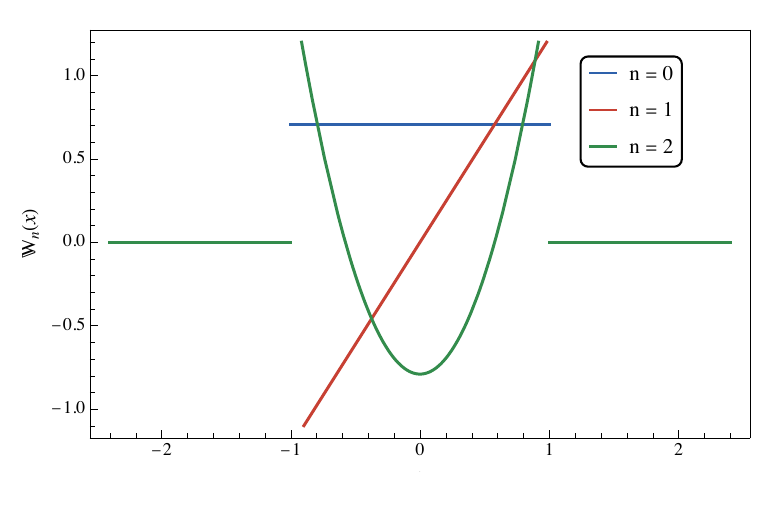}}
\hfill
{\includegraphics[width=0.48\textwidth]{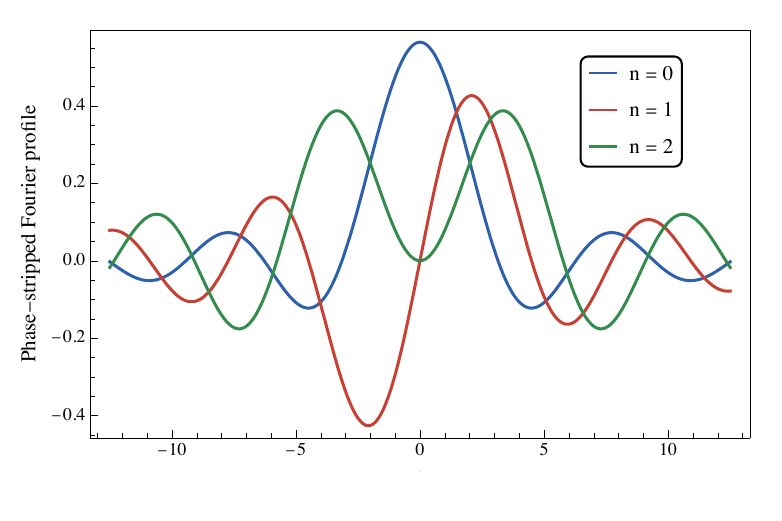}}
\caption{The first figure shows the first three compactly supported Legendre modes
(CSLMs), $\mathbb{W}_n^{-1,1}$, for~$n=0,1,2$. The~second figure shows
their corresponding phase-stripped Fourier functions. After~removal of the
constant phase factor $(-\ii)^n$, with~$c=0$ because the interval is
centered, the~Fourier functions are proportional to the spherical Bessel
functions $j_n(p)$.}
\label{fig:1ab}
\end{figure}

Figure~\ref{fig:1ab} illustrates the first three CSLMs on the
centered interval $[-1,1]$ together with their phase-stripped Fourier
functions. Together, the~two figures illustrate the
Legendre--Bessel correspondence described in
Theorem~\ref{thm:LegendreBessel}.

\unskip

\subsection{Polynomial--Trigonometric Form of the CSLM~Spectrum}
\label{subsec:polytrig}

For integer order, spherical Bessel functions admit a finite
polynomial--trigonometric representation; see lSection~10.49,
Equations~(10.49.1)--(10.49.3) in ref.~\cite{NISTDLMF}. In~the notation adopted here,
for $x\neq0$,
\begin{equation}
j_n(x)=\frac{A_n(x)\sin x+B_n(x)\cos x}{x^{n+1}},
\label{Besselpolytrig}
\end{equation}
where $A_n$ is an even polynomial and $B_n$ is an odd polynomial. The~value at $x=0$ is defined by continuity. Explicit expressions for
$A_n$ and $B_n$ are collected in Appendix~\ref{app:poly-Bessel}.

Substituting $x=\ell p/2$ into Equation~\eqref{FTWbb} gives the explicit
polynomial--trigonometric representation when $p\neq0$
\begin{equation}
\widehat{\mathbb{W}_n^{a,b}}(p)=
\sqrt{\frac{(2n+1)\ell}{2\pi}}\,e^{-\ii cp}(-\ii)^n
\frac{A_n(\ell p/2)\sin(\ell p/2)+B_n(\ell p/2)\cos(\ell p/2)}{(\ell p/2)^{n+1}}\,.
\label{FTWbbpolytrig}
\end{equation}
The value at $p=0$ is again understood by continuity. This representation
will be useful below because it makes the sampling of the CSLM spectrum
on the reciprocal lattice completely~explicit.

\section{Phase-Weighted CSLM Trains: Dirichlet and Fej\'er~Modulation}
\label{sec:finiteCSLMtrain}
\unskip


\subsection{Finite Phase-Weighted Trains and Fourier~Factorization}
\label{subsec:finitetrains}

For $m\in\mathbb N\cup\{0\}$, spacing $T>0$, and~phase increment
$\phi\in\mathbb R$, we define the finite phase-weighted CSLM train by
\begin{equation}
\Wtrain_{n,m}^{a,b;T,\phi}(x):=
\sum_{k=-m}^{m} e^{\ii k\phi}\,\mathbb{W}_n^{a,b}(x-kT).
\label{Wtrain}
\end{equation}
For $\phi=0$, this reduces to a finite train of equally spaced CSLMs.
The factor $e^{\ii k\phi}$ assigns a constant phase increment between
successive profiles and anticipates the discrete translation character
discussed in Section~\ref{sec:symmetry}.

Associated with the finite train, we introduce the phase-shifted
Dirichlet factor
\begin{equation}
D_{m,T}^{(\phi)}(p):=\sum_{k=-m}^{m}e^{\ii k(\phi-Tp)}
=\frac{\sin\,\left[(2m+1)(\phi-Tp)/2\right]}{\sin\,\left[(\phi-Tp)/2\right]}.
\label{phaseDirichlet}
\end{equation}
At points where both numerator and denominator vanish, the~quotient is understood by~continuity.

Since the standard Dirichlet kernel is even,
\begin{equation}
D_{m,T}^{(\phi)}(p)=D_m(\phi-Tp)=D_m(Tp-\phi),
\label{shiftedDirichletstandard}
\end{equation}
where $D_m$ is defined in Equation~\eqref{standardDirichlet}. Thus $T$ rescales the argument of the
standard kernel, whereas $\phi$ shifts~it.

The Fourier transform of the train follows directly from the translation
property of the Fourier transform. For~each $k$,
\[
\mathcal F\!\left[e^{\ii k\phi}\mathbb{W}_n^{a,b}(\,x-kT)\right](p)
=e^{\ii k(\phi-Tp)}\,\widehat{\mathbb{W}_n^{a,b}}(p).
\]
Summation over $k=-m,\ldots,m$ gives the following~result.

\begin{theorem}[Fourier factorization for a finite CSLM train]
\label{thm:finitetrainfactorization}
The Fourier transform of the finite phase-weighted CSLM train is
\begin{equation}
\widehat{\Wtrain_{n,m}^{a,b;T,\phi}}(p)
=\widehat{\mathbb{W}_n^{a,b}}(p)\,D_{m,T}^{(\phi)}(p).
\label{finitetrainfactorization}
\end{equation}
Using the Legendre--Bessel Fourier transform of
Theorem~\ref{thm:LegendreBessel}, this becomes
\begin{equation}
\widehat{\Wtrain_{n,m}^{a,b;T,\phi}}(p)=\sqrt{\frac{(2n+1)\ell}{2\pi}}\,
e^{-\ii cp}(-\ii)^n j_n\!\left(\frac{\ell p}{2}\right) D_{m,T}^{(\phi)}(p).
\label{finitetrainformula}
\end{equation}
\end{theorem}

Equation~\eqref{finitetrainfactorization} separates two distinct
contributions to the finite-train spectrum. The~Fourier transform of the
elementary CSLM determines the single-CSLM Fourier function through the
support width $\ell$ and the Legendre order $n$, whereas
$D_{m,T}^{(\phi)}$ contains the interference structure generated by the
finite train. The~parameters $T$, $m$, and~$\phi$ control, respectively,
the reciprocal-lattice spacing, the~finite-size narrowing of the spectral
peaks, and~the uniform shift of the reciprocal~lattice.

Taking the modulus squared of Equation~\eqref{finitetrainformula} gives
\begin{equation}
\left|
\widehat{\Wtrain_{n,m}^{a,b;T,\phi}}(p)\right|^2=\frac{(2n+1)\ell}{2\pi} 
j_n^2\!\left(\frac{\ell p}{2}\right)\left|D_{m,T}^{(\phi)}(p)\right|^2.
\label{finitetrainintensity}
\end{equation}
It is therefore natural to introduce the normalized squared Dirichlet factor
\begin{equation}
F_{m,T}^{(\phi)}(p):=\frac{1}{2m+1}\left|
D_{m,T}^{(\phi)}(p)\right|^2.
\label{shiftedFejer}
\end{equation}
This is the Fej\'er kernel of index $2m$, evaluated at the shifted and
rescaled argument $\phi-Tp$ \cite{SteinShakarchi,Zygmund}. Equivalently,
\begin{equation}
F_{m,T}^{(\phi)}(p)=\sum_{q=-2m}^{2m}\left(1-\frac{|q|}{2m+1}\right)
e^{\ii q(\phi-Tp)}.
\label{shiftedFejerseries}
\end{equation}
Consequently,
\begin{equation}
\frac{1}{2m+1}\left|
\widehat{\Wtrain_{n,m}^{a,b;T,\phi}}(p)
\right|^2=\frac{(2n+1)\ell}{2\pi} \, j_n^2\!\left(\frac{\ell p}{2}\right) F_{m,T}^{(\phi)}(p).
\label{FejerCSLM}
\end{equation}
Thus the spherical Bessel factor gives the single-CSLM
spectral-intensity function, while the Fej\'er factor describes the
finite-train interference~pattern.

We next examine the positions and widths of the spectral peaks generated
by the Dirichlet factor.  By~the triangle inequality,
\[
\left|D_{m,T}^{(\phi)}(p)\right|=\left|\sum_{k=-m}^{m}e^{ik(\phi-Tp)}\right|
\leq \sum_{k=-m}^{m}\left|e^{ik(\phi-Tp)}\right|=2m+1.
\]
For $m\geq1$, equality holds precisely when all terms in the sum
have the same phase. Since the term corresponding to $k=0$ is equal
to $1$, this is equivalent to $ e^{i(\phi-Tp)}=1.$
Hence
\[
\phi-Tp=-2\pi r, \qquad r\in\mathbb Z,
\]
and the maxima occur at the points
\begin{equation}
p_r=\frac{2\pi r+\phi}{T}, \qquad r\in\mathbb Z.
\label{combpositions}
\end{equation}
At these points, $D_{m,T}^{(\phi)}(p_r)=2m+1$. 

The points $p_r$ form an equally spaced reciprocal lattice, since
\begin{equation}
\Delta p_{\mathrm{lattice}}:=p_{r+1}-p_r
=\frac{2\pi}{T}.
\label{combspacing}
\end{equation}
Thus, $T$ determines the reciprocal-lattice spacing, whereas the phase
increment $\phi$ produces a uniform shift $\phi/T$ of the whole lattice
relative to the case of $\phi=0$.

The width of each finite-train spectral tooth follows directly from the
local form of the Dirichlet factor. In~a neighborhood of $p_r$, we can write
$p=p_r+\delta p.$ Then
\[
\phi-Tp=-2\pi r-T\delta p,
\]
and the signs generated by the integer $r$ cancel between numerator
and denominator in Equation~\eqref{phaseDirichlet}. Therefore,
\begin{equation}
D_{m,T}^{(\phi)}(p_r+\delta p)=\frac{\sin\,\left[(2m+1)T\delta p/2\right]}
{\sin\,\left[T\delta p/2\right]}\,.
\label{localDirichlettooth}
\end{equation}
The local function of each tooth is consequently independent of both
$r$ and $\phi$: the phase increment shifts the reciprocal lattice
without changing the shape or width of its \mbox{individual~peaks.}

For $m\geq1$, the~two zeros nearest the maximum at $\delta p=0$ are
determined by
\[
\frac{(2m+1)T\delta p}{2}=\pm\pi,
\]
and hence
\begin{equation}
\delta p=\pm\frac{2\pi}{(2m+1)T}\,.
\label{nearesttoothzeros}
\end{equation}
The corresponding zero-to-zero width of the central lobe of each spectral peak is
\begin{equation}
\Delta p_{\mathrm{tooth}}=\frac{4\pi}{(2m+1)T}\,.
\label{toothwidth}
\end{equation}
Thus the peak width scales as $(2m+1)^{-1}$. Combining
Equations~\eqref{combspacing} and \eqref{toothwidth} gives
\begin{equation}
\frac{\Delta p_{\mathrm{tooth}}}
{\Delta p_{\mathrm{lattice}}}=\frac{2}{2m+1}.
\label{relativetoothwidth}
 \end{equation}
Hence $T$ controls the separation between neighboring spectral peaks,
whereas $2m+1$ controls their width relative to that separation.
Notice that $\Delta p_{\mathrm{tooth}}$ is a zero-to-zero width,
rather than a full width at half~maximum.

\begin{figure}[H]
{\includegraphics[width=0.495\textwidth]{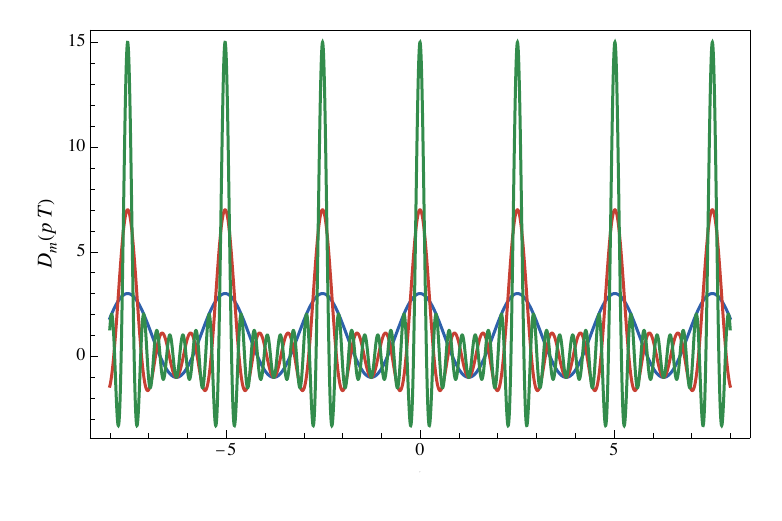}}
\hfill
{\includegraphics[width=0.495\textwidth]{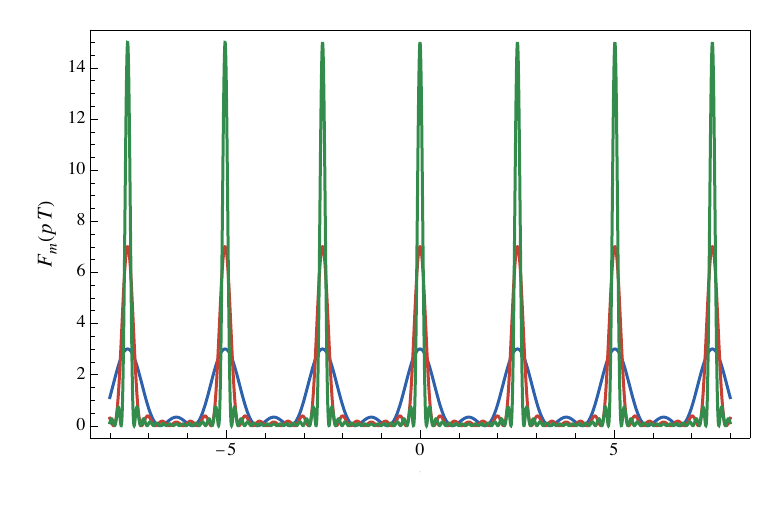}}
\caption{The first figure shows the Dirichlet amplitude factor for $m=1,3,7$ at
fixed spacing $T=2.5$ and $\phi=0$. The~blue, red, and~green curves
correspond respectively to $m=1,3,7$. The~second figure shows the
corresponding Fej\'er kernels, using the same color convention.}
\label{fig:2}
\end{figure}

Figure~\ref{fig:2} illustrates the Dirichlet amplitude
factor and the corresponding Fej\'er kernel. The~reciprocal-lattice
spacing remains fixed as $m$ varies, whereas increasing the number
$2m+1$ of translated copies produces progressively narrower~peaks.

\begin{figure}[H]
\centering
\includegraphics[width=0.75\textwidth]
{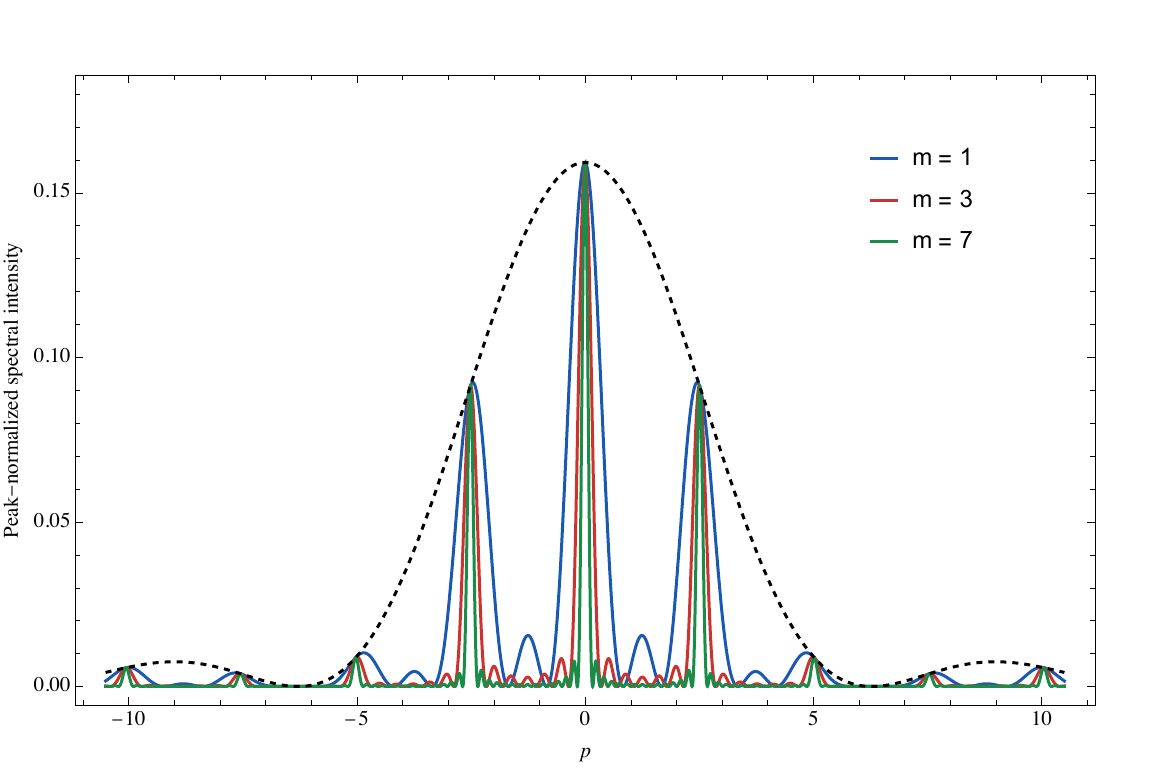}
\caption{Peak-normalized spectral intensity for finite trains of the
$n=0$ CSLM with $\ell=1$, $T=2.5$, $\phi=0$, and~$m=1,3,7$. 
The dashed black curve represents the
single-CSLM spherical Bessel intensity envelope
$|\widehat{\mathbb{W}_0}(p)|^2$. Increasing $m$ produces
progressively narrower spectral peaks.}
\label{fig:3}
\end{figure}

Figure~\ref{fig:3} shows how this interference
structure is modulated by the Fourier function of the elementary CSLM.
For visual comparison, we divide the finite-train spectral intensity by
$(2m+1)^2$, obtaining
\begin{equation}
\frac{1}{(2m+1)^2}\left|\widehat{\mathcal W}_{n,m}^{a,b;T,\phi}(p)\right|^2
=\left|\widehat{\mathbb W_n^{a,b}}(p)\right|^2
\frac{\left|D_{m,T}^{(\phi)}(p)\right|^2}{(2m+1)^2}.
\label{peaknormalizedintensity}
\end{equation}

Since the normalized squared Dirichlet factor
${|D_{m,T}^{(\phi)}(p)|^2}/{(2m+1)^2}$
is bounded by unity, the~single-CSLM intensity
$\left|\widehat{\mathbb W_n^{a,b}}(p)\right|^2$ 
is an upper envelope for the peak-normalized finite-train intensity.
At the reciprocal-lattice points $p_r$, the~normalized Dirichlet factor
equals unity, so the spectral peaks attain the value of the elementary
CSLM envelope at those~points.


\begin{figure}[H]
\centering
\includegraphics[width=0.75\textwidth]{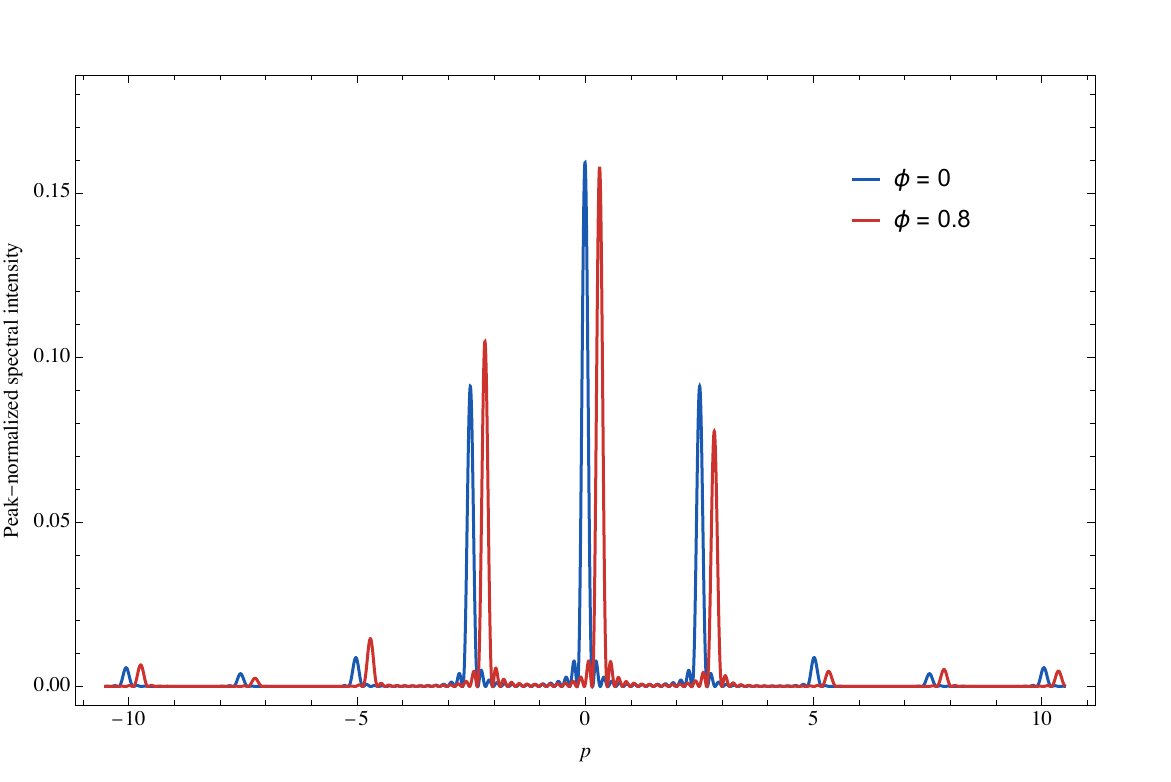}
\caption{Peak-normalized
 spectral intensity for an $n=0$ CSLM train with
$m=7$, $\ell=1$, and~\mbox{$T=2.5$.} 
The phase increment produces a uniform shift $\phi/T$ of the
reciprocal lattice, from~$2\pi\mathbb Z/T$ to
$\phi/T+2\pi\mathbb Z/T$, without~changing either the lattice
spacing $2\pi/T$ or the local width of the individual  spectral peaks. }
\label{fig:4}
\end{figure}

Finally, the~role of the phase increment is particularly simple.
According to \mbox{Equation~\eqref{combpositions},} changing $\phi$ shifts every
reciprocal-lattice point by the same amount,
\begin{equation}
\Delta p_{\phi}=\frac{\phi}{T}\,,
\label{phaseshift}
\end{equation}
relative to the case of $\phi=0$. The~lattice spacing and the local
Dirichlet peak width remain unchanged. Figure~\ref{fig:4}
illustrates this uniform displacement for fixed $m$, $\ell$, and~$T$.


\subsection{Infinite-Train Limit and Reciprocal Spectral~Comb}
\label{subsec:infinitelimit}

We now consider the limit in which the number of translated CSLMs tends
to infinity, while the spacing $T$ and the phase increment $\phi$ remain
fixed. The~progressive narrowing of the finite-train peaks suggests the
emergence of a discrete spectrum supported on the reciprocal lattice
introduced in Equation~\eqref{combpositions}. This limiting process cannot
be understood pointwise, since the Dirichlet kernels do not converge as
ordinary functions. The~appropriate framework is therefore that of
tempered~distributions.

More precisely, all the distributional limits below are understood in
the weak topology
$\,\sigma\bigl(\mathcal S'(\mathbb R),\mathcal S(\mathbb R)\bigr).\,$
Thus, $u_m\to u$ in $\mathcal S'(\mathbb R)$ means that
$\, \langle u_m,\psi\rangle \to \langle u,\psi\rangle\,$ 
for every $\,\psi\in\mathcal S(\mathbb R).$

The distributional form of the Poisson summation formula is
\begin{equation}
\sum_{k\in\mathbb Z}e^{-\ii kTp}=
\frac{2\pi}{T}\sum_{r\in\mathbb Z}
\delta\!\left(p-\frac{2\pi r}{T}\right),\qquad
\text{in }\mathcal S'(\mathbb R),
\label{Poissoncomb}
\end{equation}
see, for~example, Ref.~\cite{Lighthill1958}.
Multiplying the $k$-th term by the character $e^{\ii k\phi}$ gives
the \mbox{shifted form}
\begin{equation}
\sum_{k\in\mathbb Z}e^{\ii k(\phi-Tp)}=
\frac{2\pi}{T}\sum_{r\in\mathbb Z}\delta(p-p_r),
\label{Poissoncombshifted}
\end{equation}
where  $\, p_r=({2\pi r+\phi})/{T}, \; r\in\mathbb Z.$

Let us make explicit the meaning of
Equation~\eqref{Poissoncombshifted} and the normalization entering this
identity. First, the~shifted Dirac comb
$\, \sum_{r\in\mathbb Z}\delta(p-p_r) \,$ defines a tempered distribution. Indeed, for~$\psi\in\mathcal S(\mathbb R)$ and $M>1$,
\begin{equation}
|\psi(p)| \leq q_M(\psi)(1+|p|)^{-M},\qquad
q_M(\psi) =\sup_{p\in\mathbb R} (1+|p|)^M|\psi(p)|.
\label{Sfunction}
\end{equation}
Since
\[
|p_r| = \frac{|2\pi r+\phi|}{T}
\geq \frac{2\pi|r|-|\phi|}{T},
\]
we have, for~$|r|$ sufficiently large,$\, |p_r|\geq\frac{\pi}{T}|r|.\,$ 
Consequently,
\begin{equation}
\sum_{r\in\mathbb Z}(1+|p_r|)^{-M}<\infty,
\label{Sseries}
\end{equation}
and therefore
\begin{equation}
\sum_{r\in\mathbb Z}|\psi(p_r)| \leq
C_{M,T,\phi}\,q_M(\psi)<\infty.
\label{Sconvergence}
\end{equation}
Hence
\[
\left\langle
\sum_{r\in\mathbb Z}\delta(p-p_r),\psi \right\rangle
=\sum_{r\in\mathbb Z}\psi(p_r)
\]
is a continuous linear functional on $\mathcal S(\mathbb R)$.

To make explicit the normalization and the phase shift in the Poisson
formula, set
$\, h={2\pi}/{T}.\,$ The Poisson summation formula for the $h$-periodization of
$\psi\in\mathcal S(\mathbb R)$   gives
\[
\sum_{r\in\mathbb Z}\psi(x+rh)=
\frac{\sqrt{2\pi}}{h}\sum_{k\in\mathbb Z}
\widehat{\psi}\left(\frac{2\pi k}{h}\right) e^{2\pi\ii kx/h}\,,
\]
see, for~example, Ref.~\cite{Lighthill1958}.
Since $h=2\pi/T$, this becomes
\[
\sum_{r\in\mathbb Z}
\psi\left(x+\frac{2\pi r}{T}\right)=
\frac{T}{\sqrt{2\pi}}\sum_{k\in\mathbb Z}
\widehat{\psi}(kT)e^{\ii kTx}.
\]
Evaluating at $x=\phi/T$ yields
\begin{equation}
\sqrt{2\pi}
\sum_{k\in\mathbb Z}e^{\ii k\phi}\widehat{\psi}(kT)
=\frac{2\pi}{T}\sum_{r\in\mathbb Z}\psi(p_r).
\label{shiftedPoissontest}
\end{equation}
This is the shifted Poisson summation formula corresponding to the
Fourier convention adopted in this paper.

Since $D_{m,T}^{(\phi)}$ is the symmetric partial sum of the series on
the left-hand side of \mbox{Equation~\eqref{Poissoncombshifted},} its weak limit
can now be made explicit. 
For every
$\psi\in\mathcal S(\mathbb R)$,
\begin{equation}
\left\langle D_{m,T}^{(\phi)},\psi\right\rangle=
\int_{\mathbb R}D_{m,T}^{(\phi)}(p)\psi(p)\,dp
=\sqrt{2\pi}\sum_{k=-m}^{m} e^{\ii k\phi}\widehat\psi(kT)
\end{equation}
Hence
\begin{equation}
\left\langle D_{m,T}^{(\phi)},\psi\right\rangle \xrightarrow[m\to\infty]{}
\sqrt{2\pi}\sum_{k\in\mathbb Z} e^{\ii k\phi}\widehat\psi(kT)
=\frac{2\pi}{T}\sum_{r\in\mathbb Z}\psi(p_r),
\label{Dirichletweakproof}
\end{equation}
where the series over $k$ converges absolutely because
$\widehat{\psi}\in\mathcal S(\mathbb R)$, and~in the last step we have
used Equation~\eqref{shiftedPoissontest}. 
Therefore,
\begin{equation}
D_{m,T}^{(\phi)}(p)
\;\xrightarrow[m\to\infty]
{\sigma(\mathcal S',\mathcal S)}\;
\frac{2\pi}{T}\sum_{r\in\mathbb Z}\delta(p-p_r).
\label{Dirichletcomblimit}
\end{equation}
Thus, at~the amplitude level, the~finite Dirichlet modulation converges
distributionally to a shifted reciprocal Dirac~comb.

Combining Equation~\eqref{Dirichletcomblimit} with the finite-train
factorization formula \eqref{finitetrainfactorization} gives
\begin{equation}
\widehat{\Wtrain_{n,m}^{a,b;T,\phi}}(p)
\;\xrightarrow[m\to\infty]{\mathcal S'}\;
\frac{2\pi}{T}\sum_{r\in\mathbb Z}
\widehat{\mathbb W_n^{a,b}}(p_r)\delta(p-p_r).
\label{combamplitude}
\end{equation}

Let us justify explicitly the multiplication by the Fourier transform
of the elementary CSLM. Since $\mathbb W_n^{a,b}$ has compact support
and belongs to $\, L^1(\mathbb R),\,$
$\,\widehat{\mathbb W_n^{a,b}}\in C^\infty(\mathbb R),\,$ and for every $\, q\geq0,\,$
\[
\frac{d^q}{dp^q} \widehat{\mathbb W_n^{a,b}}(p)
=\frac{1}{\sqrt{2\pi}}\int_a^b(-\ii x)^q \mathbb W_n^{a,b}(x)e^{-\ii px}\,dx.
\]
Hence
\[
\sup_{p\in\mathbb R},\left|\frac{d^q}{dp^q}
\widehat{\mathbb W_n^{a,b}}(p)\right|
\leq \frac{1}{\sqrt{2\pi}}
\int_a^bm|x|^q|\mathbb W_n^{a,b}(x)|\,dx <\infty.
\]
Thus multiplication by $\widehat{\mathbb W_n^{a,b}}$ maps
$\mathcal S(\mathbb R)$ continuously into itself and consequently
defines a continuous multiplier on $\mathcal S'(\mathbb R)$. In~particular,
\[
\widehat{\mathbb W_n^{a,b}}(p)
\sum_{r\in\mathbb Z}\delta(p-p_r) =
\sum_{r\in\mathbb Z}
\widehat{\mathbb W_n^{a,b}}(p_r)\delta(p-p_r).
\]

The limiting spectrum is therefore concentrated on the reciprocal
lattice, and~the complex amplitude carried by each lattice point is
obtained by sampling the Fourier transform of the elementary CSLM.
From Theorem~\ref{thm:LegendreBessel},
\begin{equation}
\widehat{\mathbb W_n^{a,b}}(p_r)=
\sqrt{\frac{(2n+1)\ell}{2\pi}}\,
e^{-\ii cp_r} (-\ii)^n j_n\!\left(\frac{\ell p_r}{2}\right).
\label{combweightspr}
\end{equation}
Thus the positions of the spectral lines are determined entirely by
the translation parameters $T$ and $\phi$, whereas their amplitudes
are determined by sampling the Legendre--Bessel Fourier profile of the
elementary CSLM at the reciprocal-lattice~points.

A complementary description is obtained at the intensity level. The~normalized squared Dirichlet factor
\begin{equation}
F_{m,T}^{(\phi)}(p)=
\frac{1}{2m+1}\left|D_{m,T}^{(\phi)}(p)\right|^2
\label{Fejer42}
\end{equation}
is nonnegative and coincides with the shifted and rescaled Fej\'er
kernel introduced~above.

Its distributional limit may be established directly. Expanding the
square gives
\begin{equation}
F_{m,T}^{(\phi)}(p)=
\sum_{|k|\leq2m} \left(1-\frac{|k|}{2m+1}\right) e^{\ii k(\phi-Tp)}.
\label{FejerFourier42}
\end{equation}
Hence, for~every $\psi\in\mathcal S(\mathbb R)$,
\begin{equation}
\left\langle F_{m,T}^{(\phi)},\psi\right\rangle =
\sqrt{2\pi} \sum_{|k|\leq2m} \left(1-\frac{|k|}{2m+1}\right)
e^{\ii k\phi}\widehat{\psi}(kT).
\label{Fejerweakproof}
\end{equation}
For each fixed $k$,
\[
1-\frac{|k|}{2m+1}\;\xrightarrow{m\to\infty}\;1
\]
while these coefficients are bounded in modulus by $1$. 

Since $\psi\in\mathcal S(\mathbb R)$, its Fourier transform $\widehat{\psi}$ also belongs
to the Schwartz space.
Therefore, applying the same argument as in Equations~\eqref{Sfunction} and \eqref{Sconvergence}, we conclude that
$\, \sum_{k\in\mathbb Z} |\widehat{\psi}(kT)|<\infty.\,$ 
Hence, dominated convergence justifies the termwise limit, and~\mbox{Equation~\eqref{shiftedPoissontest}} then yields
\[
\lim_{m\to\infty} \left\langle F_{m,T}^{(\phi)},\psi\right\rangle=
\frac{2\pi}{T} \sum_{r\in\mathbb Z}\psi(p_r).
\]
Therefore,

\begin{equation}
F_{m,T}^{(\phi)}(p) \;\xrightarrow[m\to\infty]
{\sigma(\mathcal S',\mathcal S)}\;
\frac{2\pi}{T}\sum_{r\in\mathbb Z}\delta(p-p_r).
\label{Fejercomblimit}
\end{equation}

Although the Dirichlet and Fej\'er factors have very different
finite-$m$ behavior, they converge to the same reciprocal Dirac comb
in the sense of tempered distributions. The~distinction lies in the
quantity being approximated: the Dirichlet factor is an oscillatory
kernel acting at the complex-amplitude level, whereas the Fej\'er
factor is a nonnegative kernel governing the normalized spectral
intensity.

Since $|\widehat{\mathbb W_n^{a,b}}|^2$ is also a multiplier of
$\mathcal S(\mathbb R)$, \mbox{Equation~\eqref{Fejercomblimit}} may be
multiplied by this function.
Using Equation~\eqref{FejerCSLM}, one obtains
\begin{equation}
\frac{1}{2m+1} \left| \widehat{\Wtrain_{n,m}^{a,b;T,\phi}}(p) \right|^2
\;\xrightarrow[m\to\infty]{\mathcal S'}\; \frac{2\pi}{T}
\sum_{r\in\mathbb Z} \left| \widehat{\mathbb W_n^{a,b}}(p_r) \right|^2 \delta(p-p_r),
\label{combintensitygeneral}
\end{equation}
or, using Theorem~\ref{thm:LegendreBessel},
\begin{equation}
\frac{1}{2m+1} \left| \widehat{\Wtrain_{n,m}^{a,b;T,\phi}}(p) \right|^2
\;\xrightarrow[m\to\infty]{\mathcal S'}\;
\frac{(2n+1)\ell}{T} \sum_{r\in\mathbb Z}
j_n^2\!\left(\frac{\ell p_r}{2}\right) \delta(p-p_r).
\label{combintensity}
\end{equation}

Thus the Dirichlet and Fej\'er limits describe two complementary aspects
of the same reciprocal-lattice structure. At~the amplitude level, the~Dirichlet sequence produces complex weights
$\widehat{\mathbb W_n^{a,b}}(p_r)$, whereas at the normalized-intensity
level the Fej\'er sequence produces the nonnegative weights
$|\widehat{\mathbb W_n^{a,b}}(p_r)|^2$. In~both cases, the~reciprocal-lattice geometry is determined entirely by $T$ and $\phi$,
while the spectral weights are determined by sampling the
Legendre--Bessel Fourier profile of the elementary~CSLM.

This separation will acquire a direct symmetry interpretation in
Section~\ref{sec:symmetry}.


\section{Discrete Translation Symmetry and Its Fourier~Dual}
\label{sec:symmetry}

The reciprocal spectral lattice obtained in the previous section admits
a direct symmetry interpretation. Its positions can in fact be derived
from the discrete translation symmetry of the infinite CSLM train,
independently of the Dirichlet and Fej\'er kernel~limits.


\subsection{Infinite CSLM Trains and Translation~Characters}
\label{subsec:translationcharacter}

Let $\mathcal T_T$ denote translation by one lattice spacing:
\begin{equation}
(\mathcal T_T f)(x):=f(x+T).
\label{translationoperator}
\end{equation}

For a fixed CSLM, define the corresponding infinite phase-weighted train
by
\begin{equation}
\Wtrain_{n,\infty}^{a,b;T,\phi}(x) :=
\sum_{k\in\mathbb Z} e^{\ii k\phi}\, \mathbb W_n^{a,b}(x-kT).
\label{infiniteWtrain}
\end{equation}

It is useful to distinguish clearly between the translation operator
$\mathcal T_T$ and the translated copies appearing in the train. With~the convention in Equation~\eqref{translationoperator}, the~operator
$\mathcal T_T$ shifts the argument by $+T$, whereas
$\mathbb W_n^{a,b}(x-kT)$ represents the $k$-th copy of the elementary
CSLM, geometrically displaced to the right by $kT$.

The sum in Equation~\eqref{infiniteWtrain} is locally finite for every
$T>0$, independently of whether neighboring profiles are separated,
adjacent, or~overlapping. Since
$\, \supp\mathbb W_n^{a,b}=[a,b],\,$ the support of the $k$-th translated profile is
$[a+kT,b+kT]$. At~a fixed point $x$, the~$k$-th term can be nonzero only
if $\, x-kT\in[a,b],\,$ or equivalently
\begin{equation}
\frac{x-b}{T} \leq k\leq \frac{x-a}{T}.
\label{localfinitenessinterval}
\end{equation}
The interval in Equation~\eqref{localfinitenessinterval} has length
$\ell/T$, where $\ell=b-a,\,$ and therefore the number $N(x)$ of translated profiles that
can contribute satisfies
\begin{equation}
N(x) \leq \left\lfloor\frac{\ell}{T}\right\rfloor+1,
\label{overlapbound}
\end{equation}
uniformly in $x$.

This also makes explicit the three geometric regimes. If~$\ell<T$, 
the~translated supports are separated; if $\ell=T$, neighboring supports are
adjacent and may meet at their endpoints; and if $\ell>T$, several
neighboring profiles overlap. In~all three cases the number of
contributing profiles at a fixed point remains uniformly~finite.

The family of translated supports is also locally finite in the usual
sense. If \linebreak $K=[A,B]\subset\mathbb R$ is compact and
$[a+kT,b+kT]\cap K\neq\varnothing$, then
\begin{equation}
\frac{A-b}{T} \leq k\leq \frac{B-a}{T},
\label{compactlocalfiniteness}
\end{equation}
so that only finitely many translated supports can intersect $K$.

Since $\mathbb W_n^{a,b}$ is bounded and $|e^{\ii k\phi}|=1$,
Equation~\eqref{overlapbound} gives
\begin{equation}
\left| \Wtrain_{n,\infty}^{a,b;T,\phi}(x) \right| \leq
\left(\left\lfloor\frac{\ell}{T}\right\rfloor+1 \right)
\|\mathbb W_n^{a,b}\|_\infty = \left(
\left\lfloor\frac{\ell}{T}\right\rfloor+1 \right)\,\sqrt{\frac{2n +1}{\ell}},
\label{infiniteWtrainbound}
\end{equation}
where $\, \|\mathbb W_n^{a,b}\|_\infty \,$  is the infinity norm, or~equivalently the supremum norm, of~the function $\, \mathbb W_n^{a,b}\,$.
Thus the infinite train is a bounded locally integrable function and
therefore defines a regular tempered distribution. 

The map $\, \chi_\phi:\mathbb Z\longrightarrow U(1),\,$ such that  $\,\chi_\phi(k)=e^{\ii k\phi},\,$ 
is a one-dimensional unitary character of the discrete translation~group.

\begin{proposition}[discrete translation character]
\label{prop:translationcharacter}
For every $T>0$, the~infinite phase-weighted CSLM train satisfies
\begin{equation}
\mathcal T_T \Wtrain_{n,\infty}^{a,b;T,\phi}=
e^{\ii\phi} \Wtrain_{n,\infty}^{a,b;T,\phi}.
\label{translationeigenvalue}
\end{equation}
This relation is independent of whether the translated profiles are
separated, adjacent, or~overlapping.
\end{proposition}

\begin{proof}
Using Equation~\eqref{translationoperator},
\begin{align}
(\mathcal T_T
\Wtrain_{n,\infty}^{a,b;T,\phi})(x)
&=\sum_{k\in\mathbb Z} e^{\ii k\phi}
\mathbb W_n^{a,b}(x+T-kT) \nonumber\\
&= \sum_{j\in\mathbb Z} e^{\ii(j+1)\phi}
\mathbb W_n^{a,b}(x-jT) =
e^{\ii\phi} \Wtrain_{n,\infty}^{a,b;T,\phi}(x),
\end{align}
where $j=k-1$. The~change in index is legitimate because the sum is
locally finite: at each fixed $x$ only finitely many terms are nonzero.
There is therefore no convergence ambiguity, including in the
overlapping case $\ell>T$. Since both sides define regular tempered
distributions, Equation~\eqref{translationeigenvalue} also holds in
$\,\mathcal S'(\mathbb R)$.
\end{proof}

For $\phi=0$, Equation~\eqref{translationeigenvalue} reduces to ordinary
$T$-periodicity. For~$\phi\neq0$, the~train transforms according to a
nontrivial character of the discrete translation group. Since
$\chi_{\phi+2\pi}=\chi_\phi$, the~character parameter is naturally
defined modulo $2\pi$. The~overlap geometry affects only how many
translated copies contribute locally; it does not alter the
translation-character relation. As~shown below, this relation has a
direct Fourier-space counterpart and shifts the reciprocal lattice by $\,\phi/T$.


\subsection{Boundary Symmetry Defect of a Finite~Train}
\label{subsec:boundarydefect}

The infinite phase-weighted CSLM train is an exact eigenfunction of the
translation operator $\mathcal T_T$. A~finite train, however, cannot
satisfy the same translation-character relation exactly, because~a
translation by one lattice spacing modifies its two ends. The~failure of
exact translation symmetry is therefore entirely a boundary~effect.

\begin{proposition}[boundary symmetry defect]
\label{prop:boundarydefect}

For the finite train in Equation~\eqref{Wtrain}
\begin{equation}
\begin{aligned}
&\mathcal T_T\Wtrain_{n,m}^{a,b;T,\phi}(x)-e^{\ii\phi}\Wtrain_{n,m}^{a,b;T,\phi}(x)\\[1mm]
&\qquad =e^{-\ii m\phi}\,\mathbb{W}_n^{a,b}\!\left(x+(m+1)T\right)-
e^{\ii(m+1)\phi}\,\mathbb{W}_n^{a,b}\!\left(x-mT\right).
\end{aligned}
\label{boundarydefect}
\end{equation}
Thus the departure of a finite train from the translation-character
relation consists of precisely two boundary contributions.
\end{proposition}

\begin{proof}
Applying $\mathcal T_T$ \eqref{translationoperator}, we get
\begin{align}
\mathcal T_T\Wtrain_{n,m}^{a,b;T,\phi}(x)
&=\sum_{k=-m}^{m}e^{\ii k\phi}\,\mathbb{W}_n^{a,b}(x+T-kT)
=e^{\ii\phi}\sum_{j=-m-1}^{m-1}e^{\ii j\phi}\,\mathbb{W}_n^{a,b}(x-jT)\,,
\label{translatedfinitetrain}
\end{align}
where $\, j=k-1.\,$  On the other hand,
\begin{equation}
e^{\ii\phi}\Wtrain_{n,m}^{a,b;T,\phi}(x)
=e^{\ii\phi}\sum_{j=-m}^{m}e^{\ii j\phi}\,\mathbb{W}_n^{a,b}(x-jT).
\label{characterfinitetrain}
\end{equation}
The terms with $\,j=-m,-m+1,\ldots,m-1\,$  
are common to Equations~\eqref{translatedfinitetrain} and
\eqref{characterfinitetrain} and cancel upon subtraction. Only the
term $j=-m-1$ from the translated train and the term $j=m$ from the
original train survive, yielding Equation~\eqref{boundarydefect}.
\end{proof}

The right-hand side of Equation~\eqref{boundarydefect} is the
\emph{boundary symmetry defect}. The~first term represents the CSLM
entering the translated train at the left boundary, while the second
represents the CSLM lost at the right boundary. The~phase factors modify
their complex weights but not their positions or~supports.

For $\,\phi=0,\,$ Equation~\eqref{boundarydefect} reduces to
\begin{equation}
\mathcal T_T \Wtrain_{n,m}^{a,b;T,0}(x)-\Wtrain_{n,m}^{a,b;T,0}(x)
=\mathbb{W}_n^{a,b}\!\left(x+(m+1)T\right)-\mathbb{W}_n^{a,b}\!\left(x-mT\right).
\label{boundarydefectphi0}
\end{equation}
Thus all $2m$ common interior profiles cancel exactly, leaving only one
entering profile at the left boundary and one lost profile at the right
boundary.

\begin{figure}[H]
\centering
\includegraphics[width=0.90\textwidth]{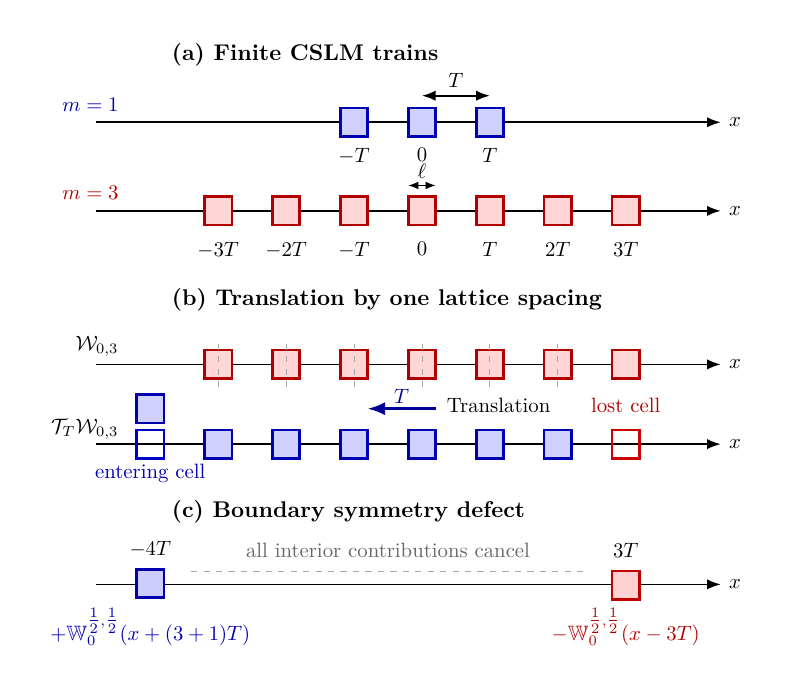}
\caption{Boundary symmetry defect of a finite CSLM train for $n=0$,
$\ell=1$, $T=2.5$, and~$\phi=0$.
(\textbf{a}) Finite trains with $m=1$ and $m=3$.
(\textbf{b}) Translation of the $m=3$ train by one lattice spacing to the left.
(\textbf{c}) The resulting defect consists only of the two boundary terms in
Equation~\eqref{boundarydefectphi0}.}
\label{fig:5}
\end{figure}

Figure~\ref{fig:5} illustrates this mechanism for the
centered $n=0$ CSLM \eqref{Wbbdefinition}    supported on the centered interval 
$[a,b]=[-1/2,1/2]$, with~  $\ell=1,$  $T=2.5,$ and $ \phi=0$.
 For $m=3$, the~original train \eqref{Wtrain}  contains seven profiles centered at
$-3T,-2T,-T,0,T,2T,3T$, whereas, with~our convention
$(\mathcal T_T f)(x)=f(x+T)$, the~translated train contains profiles centered
at  $-4T,-3T,-2T,-T,0,T,2T$.
The six common profiles therefore cancel in the difference; the profile at
$-4T$ enters and the profile at $3T$ is~lost.

The localization of the defect follows immediately from the compact
support of the elementary CSLM. Since $\supp\mathbb{W}_n^{a,b}=[a,b],$ one has
\begin{equation}
\supp\!\left[\mathbb{W}_n^{a,b}(\,x+(m+1)T)\right]
=[a-(m+1)T,b-(m+1)T],
\label{leftboundarysupport}
\end{equation}
and
\begin{equation}
\supp\!\left[\mathbb{W}_n^{a,b}(\,x-mT)\right]
=[a+mT,b+mT].
\label{rightboundarysupport}
\end{equation}

As $m$ increases, the~support of the first boundary term moves toward
$-\infty$, whereas the support of the second moves toward $+\infty$.
Therefore, given any fixed compact set $K\subset\mathbb R$, there exists
an integer $m_K$ such that, for~every $m\geq m_K$, both boundary terms
vanish identically on $K$. Hence, for~all $x\in K$,
\begin{equation}
\mathcal T_T \Wtrain_{n,m}^{a,b;T,\phi}(x)=
e^{\ii\phi}\,\Wtrain_{n,m}^{a,b;T,\phi}(x),\qquad m\geq m_K.
\label{localboundaryvanishing}
\end{equation}

Thus, on~every fixed compact region, a~sufficiently long finite train
satisfies exactly the same translation-character relation as the infinite
train. This is a local statement: the two boundary terms do not disappear
globally, but~their supports recede to opposite infinities as $m$ grows.
In particular, the~global norm of the boundary defect need not tend to
zero.

The boundary defect therefore gives the direct-space counterpart of the
spectral sharpening found for finite trains. As~$m\to\infty$, the~endpoints recede to infinity, exact discrete translation symmetry is
recovered locally, and~the Fourier spectrum becomes restricted to the
reciprocal lattice derived~next.


\subsection{Reciprocal Lattice from the Translation~Character}
\label{subsec:reciprocalfromsymmetry}

With the Fourier and the translation conventions  adopted in this paper \eqref{FT} and  \eqref{translationoperator}, respectively, we get
\begin{equation}
\mathcal F[\mathcal T_T f](p)=e^{\ii pT}\widehat f(p).
\label{translationfourier}
\end{equation}
Since the infinite CSLM train is a tempered distribution, Equation~\eqref{translationfourier} may be applied to
Equation~\eqref{translationeigenvalue} in $\mathcal S'(\mathbb R)$. This gives
\begin{equation}
\left(e^{\ii pT}-e^{\ii\phi}\right)\widehat{\Wtrain_{n,\infty}^{a,b;T,\phi}}(p)=0.
\label{spectralselection}
\end{equation}

Equation~\eqref{spectralselection} is the Fourier-space form of the
translation character. The~multiplier vanishes precisely when
$e^{\ii pT}=e^{\ii\phi},$  that is, at~\begin{equation}
p=p_r=\frac{2\pi r+\phi}{T},\qquad r\in\mathbb Z.
\label{reciprocallattice}
\end{equation}
Hence
\begin{equation}
\supp\widehat{\Wtrain_{n,\infty}^{a,b;T,\phi}}
\subseteq\left\{\frac{2\pi r+\phi}{T}:r\in\mathbb Z\right\}.
\label{spectralsupport}
\end{equation}

Moreover, the~zeros of
$\,e^{\ii pT}-e^{\ii\phi}\,$ at the points $p_r$ are simple. Therefore a
distribution satisfying Equation~\eqref{spectralselection} cannot contain
derivatives of Dirac deltas at those points. It must have the form
\begin{equation}
\widehat{\Wtrain_{n,\infty}^{a,b;T,\phi}}(p)=
\sum_{r\in\mathbb Z}C_r\,\delta(p-p_r),
\label{symmetrycombgeneral}
\end{equation}
for suitable complex coefficients $C_r$. Translation symmetry therefore
determines the allowed spectral positions but not the coefficients $C_r$.

For $\phi=0$, Equation~\eqref{reciprocallattice} reduces to $\frac{2\pi}{T}\mathbb Z.$ 
For a general character $\chi_\phi$, the~reciprocal lattice is shifted
to the affine lattice
\begin{equation}
\frac{\phi}{T}+\frac{2\pi}{T}\mathbb Z.
\label{affinecoset}
\end{equation}

The coefficients $C_r$ are determined by the elementary CSLM. From~the
Poisson-summation analysis of
Section~\ref{subsec:infinitelimit},  $C_r=\frac{2\pi}{T}\widehat{\mathbb{W}_n^{a,b}}(p_r),$
with $\widehat{\mathbb{W}_n^{a,b}}(p_r)$  given by \eqref{combweightspr}. Thus the discrete translation 
symmetry fixes the reciprocal-lattice
geometry, whereas the Legendre--Bessel structure of the elementary CSLM
determines the amplitudes carried by its~points.

\begin{figure}[H]
\centering
\includegraphics[width=0.90\textwidth]{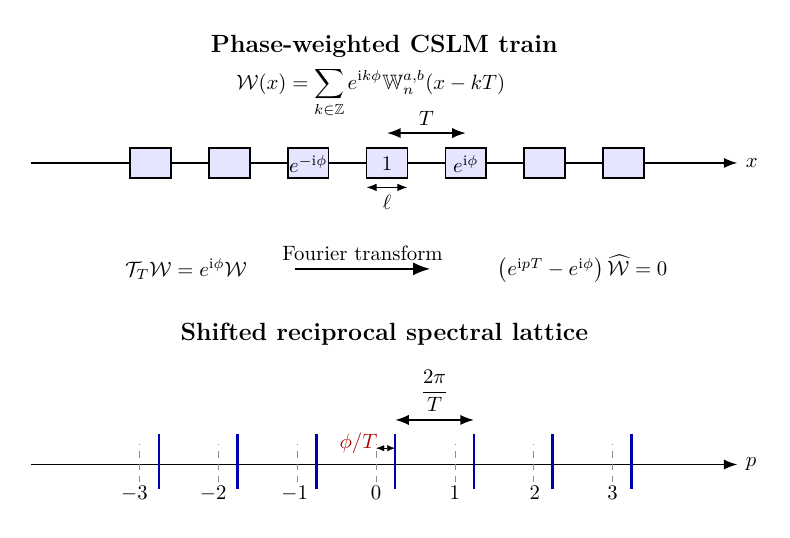}
\caption{
Discrete translation symmetry and the corresponding shifted reciprocal
lattice  $p_r=(2\pi r+\phi)/T,\;r\in\Z$. The~lattice spacing is $2\pi/T$, 
the~phase increment produces the shift $\phi/T$, and~the line amplitudes are
set by the Fourier transform of the elementary CSLM.}
\label{fig:6}
\end{figure}

Figure~\ref{fig:6} summarizes this
direct reciprocal~correspondence.

\unskip


\section{Discrete Spherical Bessel Sampling from the Periodic CSLM~Basis}
\label{sec:discreteBessel}

We now consider the special case of
$T=\ell$, and~ $\phi=0$,  for~which consecutive CSLMs occupy adjacent intervals and the infinite
train coincides almost everywhere with the $\ell$-periodic extension of a
single Legendre profile. In~this case, the~reciprocal-lattice points are
$p_r={2\pi r}/{\ell},\, r\in\mathbb Z$.

Sampling the Fourier transform of a single CSLM \eqref{combweightspr} at these points gives
\begin{equation}
\widehat{\mathbb{W}_n^{a,b}} \!\left(\frac{2\pi r}{\ell}\right)=
\sqrt{\frac{(2n+1)\ell}{2\pi}}\,e^{-2\pi\ii rc/\ell} (-\ii)^n j_n(\pi r).
\label{specialsamples}
\end{equation}
Thus, in~the adjacent-profile case, the~reciprocal spectrum is governed by
the discrete spherical Bessel values $j_n(\pi r)$.

The same values appear in the Fourier series of the $\ell$-periodic
extension of $W_n^{a,b}$. With~the convention
\begin{equation}
c_r^{(n)}=\frac{1}{\ell}\int_a^bW_n^{a,b}(x) e^{-2\pi\ii r x/\ell}\,dx,
\end{equation}
one obtains
\begin{equation}
c_r^{(n)}=\sqrt{\frac{2n+1}{\ell}}\,e^{-2\pi\ii rc/\ell} (-\ii)^n j_n(\pi r).
\label{FSW}
\end{equation}
Equations~\eqref{specialsamples} and \eqref{FSW} therefore express
the same discrete Legendre--Bessel structure in terms of Fourier-transform
samples and Fourier-series coefficients, respectively.

The polynomial--trigonometric representation
\eqref{Besselpolytrig} simplifies considerably on this reciprocal
lattice. For~every $r\in\mathbb Z\setminus\{0\}$,
\begin{equation}
j_n(\pi r)=\frac{(-1)^r B_n(\pi r)} {(\pi r)^{n+1}},
\label{Besselintegersamples}
\end{equation}
since $\sin(\pi r)=0$, and~$\cos(\pi r)=(-1)^r$. 
Hence the nonzero reciprocal-lattice samples may be written entirely in
terms of the odd polynomial $B_n$. This provides a direct connection
between the finite polynomial--trigonometric representation of the
spherical Bessel functions and their discrete sampling on the Fourier~lattice.

A further consequence of this sampling structure is a discrete
orthogonality~relation.

\begin{corollary}[discrete spherical Bessel orthogonality]
\label{cor:discrete-Bessel}
For all $n,m\in\mathbb N_0$,
\begin{equation}
\sum_{r\in\mathbb Z}j_n(\pi r)\,j_m(\pi r)=\frac{\delta_{nm}}{2n+1}.
\label{discreteBesselorthogonality}
\end{equation}
In particular,
\begin{equation}
\sum_{r\in\mathbb Z}j_n^2(\pi r)=\frac{1}{2n+1}.
\label{discreteBesselnorm}
\end{equation}
\end{corollary}

\begin{proof}
By an affine rescaling, it is sufficient to consider the Legendre polynomials on the standard interval \([-1,1]\), 
regarded as functions on one period of length \(2\) and extended periodically to \(\mathbb R\). 
The corresponding Fourier coefficients are
\begin{equation}
a_r^{(n)}=\frac{1}{2}\int_{-1}^{1}P_n(x)e^{-\ii\pi r x}\,dx
=(-\ii)^n j_n(\pi r),
\label{PrFouriercoeff}
\end{equation}
where Equation~\eqref{LegendreBessel} has been~used.

Applying the Parseval identity for inner products to $P_n$ and $P_m$ gives
\begin{equation}
\frac{1}{2}
\int_{-1}^{1}P_n(x)P_m(x)\,dx=
\sum_{r\in\mathbb Z} a_r^{(n)} \overline{a_r^{(m)}}.
\label{ParsevalLegendre}
\end{equation}
Substitution of Equation~\eqref{PrFouriercoeff} yields
\begin{equation}
\frac{1}{2} \int_{-1}^{1}P_n(x)P_m(x)\,dx
=(-\ii)^n\ii^m\sum_{r\in\mathbb Z} j_n(\pi r)j_m(\pi r).
\end{equation}
Using the Legendre orthogonality relation
\begin{equation}
\frac{1}{2}
\int_{-1}^{1}P_n(x)P_m(x)\,dx=\frac{\delta_{nm}}{2n+1}\,.
\end{equation}
Because $(-\ii)^n\,\ii^m=1$ when $n=m$, while the right-hand side of the
Legendre orthogonality relation vanishes when $n\neq m$, one obtains
Equation~\eqref{discreteBesselorthogonality}. The~diagonal case
$n=m$ immediately gives Equation~\eqref{discreteBesselnorm}.
\end{proof}

It is useful to distinguish the two parity cases in
Equation~\eqref{discreteBesselorthogonality}. Since $j_n(-x)=(-1)^n j_n(x),$ 
the product $j_n(\pi r)j_m(\pi r)$ is odd under $r\mapsto-r$ whenever
$n+m$ is odd. In~that case, the~vanishing of the sum for $n\neq m$
follows directly from the symmetry of the lattice. For~unequal degrees
of the same parity, however, the~cancellation is nontrivial and reflects
the Fourier--Legendre orthogonality encoded in Parseval's~identity.

The result should therefore be regarded as a discrete formulation of
classical Fourier--Legendre and Parseval relations rather than as a new
special-function identity. For~unequal degrees of the same parity, the~spherical-Bessel orthogonality relation is equivalent, through
$j_n(z)=\sqrt{\pi/(2z)}\,J_{n+1/2}(z)$, to~the identity for Bessel
functions obtained by Dixit et al.~(\cite{DixitJiuMollVignat2015}; Corollary~5.5),
\begin{equation}
\sum_{r=1}^{\infty}\frac{1}{r}
J_{n+\frac12}(\pi r) J_{m+\frac12}(\pi r)=0,
\qquad n\neq m, \qquad  n\equiv m\pmod 2.
\label{Dixitrelation}
\end{equation}
Dixit et al. identify this relation as a limiting case of entry
5.7.24.4 in Prudnikov et al.~\cite{Prudnikov1986}. The~sampling interpretation developed here is also
closely related to the Fourier--Legendre sampling approach of Kuwata and
Kawaguchi~\cite{KuwataKawaguchi2020}. The~distinction is that, in~the
present construction, the~discrete sampling lattice is not introduced
through a sampling theorem: it is first selected by the translation
character of the infinite train, and~the Legendre--Bessel profile is then
evaluated at those symmetry-selected reciprocal-lattice points.


\section{General Compactly Supported Functions and the Legendre--Fourier Transform}
\label{sec:generalfunctions}

The construction developed above for a single CSLM extends naturally to
an arbitrary square integrable function on $[a,b]$. Since
$\{W_n^{a,b}\}_{n\geq0}$ is an orthonormal basis of $L^2([a,b])$, any
$f\in L^2([a,b])$ admits the expansion
\begin{equation}
f(x)=\sum_{n=0}^{\infty}a_n W_n^{a,b}(x),  \qquad  x\in[a,b],
\label{generalLegendreexpansion}
\end{equation}
with Legendre coefficients
\begin{equation}
a_n=\int_a^b f(x)W_n^{a,b}(x)\,dx.
\label{Legendrecoefficients}
\end{equation}
Parseval's identity gives
\begin{equation}
\sum_{n=0}^{\infty}|a_n|^2=\|f\|_{L^2([a,b])}^2.
\label{LegendreParseval}
\end{equation}

Let $\mathcal E_{[a,b]}$ denote the zero-extension operator from
$L^2([a,b])$ to $L^2(\mathbb R)$,
\begin{equation}
\left(\mathcal E_{[a,b]}f\right)(x)=
\begin{cases}
f(x), & x\in[a,b],\\[1mm]
0, & x\notin[a,b].
\end{cases}
\label{zeroextensionoperator}
\end{equation}
So, we can denote 
$\,\widetilde f:=\mathcal E_{[a,b]}f\,$ for all $\,f\in L^2([a,b]).\,$
This notation is consistent with the CSLMs introduced previously \eqref{Wbbdefinition}, since
$\,\mathbb{W}_n^{a,b}=\mathcal E_{[a,b]}W_n^{a,b}$.

It follows from Equation~\eqref{generalLegendreexpansion} that, in~$\,L^2(\mathbb R)$,
\begin{equation}
\widetilde f(x) = \sum_{n=0}^{\infty} a_n\mathbb W_n^{a,b}(x).
\label{generalCSLMexpansion}
\end{equation}
No pointwise convergence of the Legendre series is assumed or~required.

Let
\begin{equation}
f_N(x):= \sum_{n=0}^{N}a_nW_n^{a,b}(x), \qquad x\in[a,b],
\label{truncatedlegendre}
\end{equation}
and let
\begin{equation}
\widetilde f_N(x):= \mathcal E_{[a,b]}f_N(x)
= \sum_{n=0}^{N} a_n\mathbb W_n^{a,b}(x).
\label{truncatedfunction}
\end{equation}
Since the Legendre basis is complete,
\begin{equation}
f_N\longrightarrow f \qquad\text{in }L^2([a,b]).
\label{L2Legendreconvergence}
\end{equation}

Because $[a,b]$ has finite length $\ell=b-a$, the~Cauchy--Schwarz
inequality gives
\begin{equation}
\|f_N-f\|_{L^1([a,b])} \leq
\sqrt{\ell}\, \|f_N-f\|_{L^2([a,b])},
\label{L2toL1bound}
\end{equation}
so that $f_N\to f$ also in $L^1([a,b])$. After~extension by zero,
\begin{equation}
\sup_{p\in\mathbb R}
\left|\widehat{\skew{5}\widetilde f_N}(p)
- \skew{5}\widehat{\skew{5}\widetilde f}(p)\right|
\leq \frac{1}{\sqrt{2\pi}} \|\skew{5}\widetilde f_N-\skew{5}\widetilde f\|_{L^1(\mathbb R)}
\leq \sqrt{\frac{\ell}{2\pi}}\, \|f_N-f\|_{L^2([a,b])} \xrightarrow[N\to\infty]{}0.
\label{uniformFourierLegendreconvergence}
\end{equation}
Hence the Fourier transforms of the partial Legendre sums converge
uniformly on $\mathbb R$.

Moreover, $\widetilde f\in L^1(\mathbb R)$, and~therefore
$\skew{5}\widehat{\widetilde f}$ is bounded and continuous. In~particular,
\begin{equation}
\left| \skew{5}\widehat{\widetilde f}(p) \right| \leq
\frac{1}{\sqrt{2\pi}} \|\widetilde f\|_{L^1(\mathbb R)} \leq
\sqrt{\frac{\ell}{2\pi}}\, \|f\|_{L^2([a,b])}.
\label{generalFourierbounded}
\end{equation}

For each finite $N$, the~Legendre--Bessel transform of the individual
CSLMs gives
\begin{equation}
\widehat{\widetilde f_N}(p) =
\sqrt{\frac{\ell}{2\pi}}\, e^{-\ii cp}
\sum_{n=0}^{N} a_n\sqrt{2n+1}\,
(-\ii)^n j_n\!\left(\frac{\ell p}{2}\right).
\label{finitegeneralBesselexpansion}
\end{equation}

The corresponding spherical-Bessel series is in fact absolutely and
uniformly convergent. Indeed, using Parseval's identity
\eqref{LegendreParseval}, the~Cauchy--Schwarz inequality, and~the
classical spherical-Bessel completeness identity
(\cite{NISTDLMF}; Section~10.60(i))
\begin{equation}
\sum_{n=0}^{\infty} (2n+1)j_n^2(x)=1,
\label{Besselcompletenessforconvergence}
\end{equation}
we obtain from \eqref{finitegeneralBesselexpansion}
\begin{align}
\sum_{n=N+1}^{\infty} |a_n|\sqrt{2n+1}
\left| j_n\!\left(\frac{\ell p}{2}\right) \right|
&\leq \left( \sum_{n=N+1}^{\infty}|a_n|^2 \right)^{1/2}
\left( \sum_{n=N+1}^{\infty} (2n+1)
j_n^2\!\left(\frac{\ell p}{2}\right) \right)^{1/2} \nonumber\\
& \leq \left( \sum_{n=N+1}^{\infty}|a_n|^2 \right)^{1/2}.
\label{Besseluniformtail}
\end{align}
The last expression is independent of $p$ and tends to zero as
$\,N\to\infty.\,$ The factor $(-\ii)^n$ does not affect the estimate because
$|(-\ii)^n|=1$.

Combining this uniform convergence with
Equation~\eqref{uniformFourierLegendreconvergence}, we obtain
\begin{equation}
\skew{5}\widehat{\widetilde f}(p) =
\sqrt{\frac{\ell}{2\pi}}\, e^{-\ii cp}
\sum_{n=0}^{\infty} a_n\sqrt{2n+1}\,
(-\ii)^n j_n\!\left(\frac{\ell p}{2}\right),
\label{generalBesselexpansion}
\end{equation}
with uniform convergence for $p\in\mathbb R$.

Finally, the~reciprocal-lattice samples are well defined and the same
uniform \mbox{estimate gives}
\begin{equation}
\sup_{r\in\mathbb Z}
\left| \widehat{\widetilde f_N}(p_r)-
\skew{5}\widehat{\widetilde f}(p_r) \right| \leq
\sup_{p\in\mathbb R} \left| \widehat{\widetilde f_N}(p)
- \skew{5}\widehat{\widetilde f}(p) \right|
\xrightarrow[N\to\infty]{}0.
\label{uniformsampleconvergence}
\end{equation}
Thus the three notions involved are explicitly separated:
$L^2$ convergence of the Legendre expansion, uniform convergence of the
associated Fourier transforms, and~uniform convergence of the sampled
reciprocal-lattice amplitudes.


\subsection{Phase-Weighted Trains of a General Compactly Supported~Function}
\label{subsec:generalarrays}

For the zero-extended function $\widetilde f$, define the finite phase-weighted
train
\begin{equation}
\left(\mathcal P_{m,T}^{(\phi)}\widetilde f\right)(x)
:=\sum_{k=-m}^{m}\,e^{\ii k\phi}\widetilde f(x-kT),
\label{generalfinitearray}
\end{equation}
where $T>0$ is the lattice spacing and $\phi\in\mathbb R$ is the phase
increment between consecutive translated copies. For~$\phi=0$, this
reduces to the finite repetition operator introduced in
Section~\ref{sec:finiterepetition}.

The same Fourier-shift argument used for a single CSLM gives
\begin{equation}
\widehat{\mathcal P_{m,T}^{(\phi)}\widetilde f}(p)
=D_{m,T}^{(\phi)}(p)\,\skew{5}\widehat{\widetilde f}(p).
\label{generalfactorizatioformula}
\end{equation}
Combining Equations~\eqref{generalBesselexpansion} and
\eqref{generalfactorizatioformula}, one finds
\begin{equation}
\widehat{\mathcal P_{m,T}^{(\phi)}\widetilde f}(p)
=\sqrt{\frac{\ell}{2\pi}}\,e^{-\ii cp} D_{m,T}^{(\phi)}(p)
\sum_{n=0}^{\infty} a_n\sqrt{2n+1}\,(-\ii)^nj_n\!\left(\frac{\ell p}{2}\right).
\label{generalizedfactorizatioformula}
\end{equation}
Equation~\eqref{generalizedfactorizatioformula} extends the finite-train
Fourier factorization from a single CSLM to an arbitrary compactly
supported   function while retaining the same two-factor spectral structure.
The Fourier function \eqref{generalBesselexpansion}
is determined by the elementary compactly supported function, whereas
$D_{m,T}^{(\phi)}(p)$ describes the interference generated by the
phase-weighted train. Consequently, the~coefficients $\{a_n\}$ control
the spectral function of the elementary profile, while $T$, $m$, and~$\phi$
determine, respectively, the~reciprocal-lattice spacing, the~finite-train
peak width, and~the uniform shift of the reciprocal~lattice.

The corresponding infinite phase-weighted train is defined by
\begin{equation}
\left(\mathcal P_{\infty,T}^{(\phi)}\skew{1}\widetilde f\right)(x)
:=\sum_{k\in\mathbb Z}e^{\ii k\phi}\,\widetilde f(x-kT).
\label{generalinfinitearray}
\end{equation}
Since $\widetilde f$ is supported in $[a,b]$, this sum is locally finite for every
$T>0$, by~the same argument used in Section~\ref{sec:symmetry}, and~hence
defines a locally square-integrable function. Moreover, reindexing the
sum gives
\begin{equation}
\left(\mathcal P_{\infty,T}^{(\phi)}\widetilde f\right)(x+T)
=e^{\ii\phi}\left(\mathcal P_{\infty,T}^{(\phi)}\widetilde f\right)(x).
\label{generalinfinitecharacter}
\end{equation}
Its modulus is therefore $T$-periodic. Since the function is locally square-integrable, its $L^2$ norm on
intervals of fixed length is uniformly bounded, so the infinite train defines a tempered~distribution.

Since $\widetilde f\in L^1(\mathbb R)$ has compact support, its Fourier
transform is $C^\infty$, and~all its derivatives are bounded:
\[
\partial_p^q \skew{5}\widehat{\widetilde f}(p) =
\frac{1}{\sqrt{2\pi}} \int_a^b (-\ii x)^q f(x)e^{-\ii px}\,dx,
\qquad q=0,1,2,\ldots.
\]
Thus $\skew{5}\widehat{\widetilde f}$ is a multiplier of
$\mathcal S(\mathbb R)$ and therefore acts continuously on
$\mathcal S'(\mathbb R)$. This justifies multiplication of the
reciprocal Dirac comb by $\skew{5}\widehat{\widetilde f}$.

Using the distributional limit established in
Section~\ref{subsec:infinitelimit}, its Fourier transform is
\begin{equation}
\widehat{\mathcal P_{\infty,T}^{(\phi)}\widetilde f}(p)
=\frac{2\pi}{T}\sum_{r\in\mathbb Z}\skew{5}\widehat{\widetilde f}(p_r)\delta(p-p_r),
\label{generalinfinitecomb}
\end{equation}
where
$\, p_r=(2\pi r+\phi)/{T},\; r\in\mathbb Z$.

The complex amplitude carried by the $r$-th reciprocal-lattice point is
therefore \eqref{generalBesselexpansion}
\begin{equation}
\skew{5}\widehat{\widetilde f}(p_r)=\sqrt{\frac{\ell}{2\pi}}\,
e^{-\ii cp_r}\sum_{n=0}^{\infty}a_n\sqrt{2n+1}\,
(-\ii)^n j_n\!\left(\frac{\ell p_r}{2}\right).
\label{generalcombweights}
\end{equation}
At the intensity level,
\begin{equation}
\left| \skew{5}\widehat{\widetilde f}(p_r)\right|^2
=\frac{\ell}{2\pi}\left|\sum_{n=0}^{\infty}{a_n}\sqrt{2n+1}\,
(-\ii)^n j_n\!\left(\frac{\ell p_r}{2}\right)\right|^2.
\label{generalintensityweights}
\end{equation}
Unlike the spectrum of a single CSLM, the~intensity in
Equation~\eqref{generalintensityweights} contains interference terms
between different Legendre orders. The~translation symmetry fixes the
positions $p_r$ of the reciprocal lattice, whereas the coefficients
$\{a_n\}$ determine how the spectral weight is distributed among those
positions.

For the normalized intensity, the~Fej\'er limit gives
\begin{equation}
\frac{1}{2m+1}\left|\widehat{\mathcal P_{m,T}^{(\phi)}\widetilde f}(p)\right|^2\;
\xrightarrow[m\to\infty]{\mathcal S'}\;\frac{2\pi}{T}
\sum_{r\in\mathbb Z}\left|\skew{5}\widehat{\widetilde f}(p_r)\right|^2 \delta(p-p_r).
\label{generalintensitycomb}
\end{equation}
Thus the infinite-train limit separates the spectral support, fixed by
the translation symmetry, from~the spectral weights, fixed by the
Fourier transform of the elementary~function.


\subsection{Spectral Design Through Legendre~Coefficients}
\label{subsec:spectraldesign}

The preceding formulas suggest a direct spectral-design procedure.
Consider a truncated Legendre expansion $f_N$ as in
Equation~\eqref{truncatedlegendre}, with~zero extension
$\widetilde f_N$ given by \mbox{Equation~\eqref{truncatedfunction}.} Its Fourier
transform is
\begin{equation}
\widehat{\widetilde f_N}(p) =
\sqrt{\frac{\ell}{2\pi}}\, e^{-\ii cp}
\sum_{n=0}^{N} a_n\sqrt{2n+1}\,
(-\ii)^n j_n\!\left(\frac{\ell p}{2}\right).
\label{truncatedfunctionFT}
\end{equation}

Suppose that one wishes to suppress a set of reciprocal-lattice lines
$p_{r_1},\ldots,p_{r_q}$. \mbox{This requires}
\[
\widehat{\widetilde f_N}(p_{r_j})=0, \qquad j=1,\ldots,q,
\]
which is equivalent to
\begin{equation}
\sum_{n=0}^{N} a_n\sqrt{2n+1}\,
(-\ii)^n j_n\!\left(\frac{\ell p_{r_j}}{2}\right) = 0,
\qquad j=1,\ldots,q.
\label{spectralzerodesign}
\end{equation}

More generally, prescribed complex Fourier amplitudes $A_j$ at selected
lattice \linebreak \mbox{points require}
\begin{equation}
\widehat{\widetilde f_N}(p_{r_j})=A_j, \qquad j=1,\ldots,q,
\end{equation}
or equivalently
\begin{equation}
\sum_{n=0}^{N} a_n\sqrt{2n+1}\,
(-\ii)^n j_n\!\left(\frac{\ell p_{r_j}}{2}\right)
= \sqrt{\frac{2\pi}{\ell}}\, e^{\ii cp_{r_j}}A_j.
\label{spectralamplitudedesign}
\end{equation}

These constraints can be written as a finite linear system
\begin{equation}
\mathsf A\,\mathbf a=\mathbf b,
\label{spectraldesignmatrixsystem}
\end{equation}
where
\[
\mathbf a=(a_0,\ldots,a_N)^{\mathsf T}, \qquad
\mathsf A_{jn} = \widehat{\mathbb W_n^{a,b}}(p_{r_j}),
\]
and $\mathbf b$ contains the prescribed complex~amplitudes.

Existence and uniqueness are determined by the rank of $\mathsf A$. An~exact solution exists if and only if
\begin{equation}
\mathbf b\in\operatorname{Im}(\mathsf A).
\label{designexistence}
\end{equation}
If the system is square and $\mathsf A$ is nonsingular, the~solution is
unique. If~there are fewer independent constraints than coefficients and
$\mathsf A$ has full row rank, the~problem is underdetermined and admits
infinitely many solutions, among~which the minimum-norm solution may be
selected. If~the system is overdetermined, an~exact solution exists only
when $\mathbf b\in\operatorname{Im}(\mathsf A)$; otherwise, the natural
formulation is a least-squares~problem.

The numerical stability is governed by the singular values of the
sampling matrix. In~the square nonsingular case,
\begin{equation}
\kappa_2(\mathsf A) =
\frac{\sigma_{\max}(\mathsf A)}
{\sigma_{\min}(\mathsf A)}
\label{designconditionnumber}
\end{equation}
is the spectral condition number. A~small
$\sigma_{\min}(\mathsf A)$, or~equivalently a large
$\kappa_2(\mathsf A)$, signals sensitivity of the recovered Legendre
coefficients to perturbations of the prescribed data. Conversely,
perturbations of the Legendre coefficients produce
\begin{equation}
\delta\mathbf b =
\mathsf A\,\delta\mathbf a, \qquad
\|\delta\mathbf b\|_2 \leq
\|\mathsf A\|_2\,\|\delta\mathbf a\|_2.
\label{designforwardsensitivity}
\end{equation}
When $\mathsf A$ is square and nonsingular, perturbations of the data
satisfy the standard estimate
\begin{equation}
\frac{\|\delta\mathbf a\|_2}{\|\mathbf a\|_2} \leq
\kappa_2(\mathsf A)
\frac{\|\delta\mathbf b\|_2}{\|\mathbf b\|_2}.
\label{designinversesensitivity}
\end{equation}

As a concrete example, take
\[
[a,b]=[-1/2,1/2], \qquad \ell=1, \qquad T=\frac32, \qquad \phi=0,
\]
and use the even Legendre modes $n=0,2,4,6$. The~selected reciprocal
points $r=0,1,2,3$ are $\,p_r={4\pi r}/{3}.\,$
After factoring out the common non-zero normalization factor
$\,1/\sqrt{2\pi},\,$ which does not affect the rank, the~solution set, 
or~the condition number of the sampling system, the~corresponding $4\times4$ matrix is
\begin{equation}
\mathsf A=
\begin{pmatrix}
1        & 0         & 0         & 0\\
0.413497 & -0.472392 & 0.049883  & -0.001943\\
-0.206748& -0.574420 & 0.415647  & -0.078558\\
0        & 0.169921  & 0.557797  & -0.387831
\end{pmatrix}.
\label{designnumericalmatrix}
\end{equation}
This matrix has full rank and
\[
\kappa_2(\mathsf A)\simeq16.193.
\]
Imposing
\[
\mathsf A
\begin{pmatrix}
a_0\\a_2\\a_4\\a_6
\end{pmatrix}
=
\begin{pmatrix}
1\\0\\0\\0
\end{pmatrix}
\]
gives
\begin{equation}
a_0=1, \qquad a_2\simeq1.177384, \qquad
a_4\simeq3.051541, \qquad a_6\simeq4.904725.
\label{designnumericalsolution}
\end{equation}
Thus the zero-frequency normalization is preserved, while the first
three selected nonzero reciprocal-lattice amplitudes are suppressed to
numerical precision. This example also illustrates that algebraic
solvability and numerical conditioning are separate issues: the matrix
is nonsingular, but~its condition number quantifies the sensitivity of
the resulting~design.

\begin{figure}[H]
\centering
\includegraphics[width=0.75\textwidth]{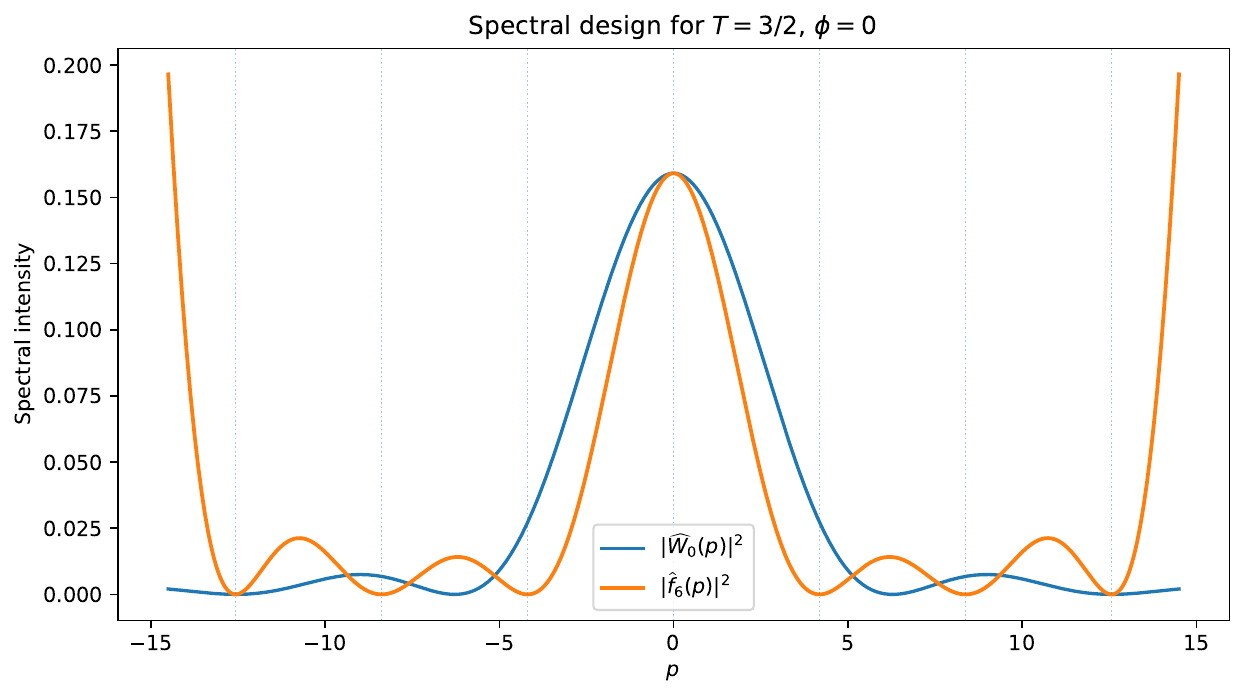}
\caption{Spectral design for $T=3/2$ and $\phi=0$. The~blue curve represents 
the reference spectral intensity $|\widehat{\mathbb W}_0(p)|^2$, 
while the orange curve corresponds to the designed profile $|\widehat f_6(p)|^2$, constructed from the even Legendre modes $n=0,2,4,6$. 
The design preserves the central reciprocal-lattice amplitude at $p_0=0$, while suppressing the first three non-zero reciprocal-lattice lines 
$p_1$, $p_2$, and~$p_3$. The~vertical dashed lines indicate the corresponding points $\pm p_1$, $\pm p_2$, and~$\pm p_3$; 
the negative-frequency zeros follow from the symmetry of the even-mode expansion.}
\label{fig:Fig_7}
\end{figure}

Figure~\ref{fig:Fig_7} displays both effects:
the progressive narrowing as the number of translated profiles increases
and the rigid reciprocal-lattice shift produced by the phase~increment.

Changing the coefficients $a_n$ modifies the spectral weights while
leaving the reciprocal lattice itself unchanged, since its positions
continue to be determined solely by $T$ and $\phi$.


\subsection{Legendre--Fourier Change of~Basis}
\label{subsec:LegendreFourierbasis}

In the special case $T=\ell$ and $\phi=0$, an~additional structure emerges behind the discrete spherical Bessel
relations obtained in Section~\ref{sec:discreteBessel}. In~this case,
the normalized Legendre basis and the centered Fourier basis form two
complete orthonormal bases of the Hilbert space $L^2([a,b])$.

Consider the centered Fourier basis
\begin{equation}
e_r(x)=\frac{1}{\sqrt{\ell}}\,\exp\!\left[\ii\frac{2\pi r}{\ell}(x-c)\right],
\qquad r\in\mathbb Z,
\label{Fourierbasisab}
\end{equation}
where $c=(a+b)/2$. The~centered coordinate $x-c$ removes the phase
associated with the position of the interval and makes the relation with
the Legendre basis \mbox{particularly~transparent.}

The matrix elements connecting the Fourier and Legendre bases are
\begin{align}
U_{rn}:=\langle e_r,W_n^{a,b}\rangle
&=\frac{1}{\sqrt{\ell}}\int_a^bW_n^{a,b}(x)e^{-\ii 2\pi r(x-c)/\ell}\,dx\nonumber\\[0.2cm]
&=\sqrt{2n+1}\,(-\ii)^n\,j_n(\pi r).
\label{Urn}
\end{align}
Thus the coefficients $U_{rn}$ are the matrix elements of the change of
basis between $\,\{W_n^{a,b}\}_{n\geq0}\,$ and
$\,\{e_r\}_{r\in\mathbb Z}\,.$

Since both families are complete orthonormal bases of $L^2([a,b])$, the~coefficient matrix defines a unitary operator
$\, U:\ell^2(\mathbb N_0)\longrightarrow\ell^2(\mathbb Z),\,$ and therefore
\[
U^\dagger U=I_{\ell^2(\mathbb N_0)}, \qquad
UU^\dagger=I_{\ell^2(\mathbb Z)}.
\]

The first identity expresses orthogonality of the columns:
\begin{equation}
\sum_{r\in\mathbb Z} \overline{U_{rn}}\,U_{rm} = \delta_{nm}.
\label{Ucolumn}
\end{equation}
Substituting Equation~\eqref{Urn}  in \eqref{Ucolumn}
one recovers the discrete spherical-Bessel orthogonality relation \eqref{discreteBesselorthogonality}
derived in Corollary~\ref{cor:discrete-Bessel} from Parseval's~identity.

Conversely, the~second identity expresses orthogonality of the rows:
\[
\sum_{n=0}^{\infty}
U_{rn}\overline{U_{sn}}= \delta_{rs},
\]
and hence
\begin{equation}
\sum_{n=0}^{\infty}
(2n+1)j_n(\pi r)j_n(\pi s)=\delta_{rs},
\qquad r,s\in\mathbb Z.
\label{Besselroworthogonality}
\end{equation}
Thus the two discrete spherical-Bessel identities are precisely the two
complementary orthogonality relations of a single unitary
Legendre--Fourier change of basis: column orthogonality corresponds to
$U^\dagger U=I$, while row orthogonality corresponds to
$UU^\dagger=I$.

The second orthogonality relation \eqref{Besselroworthogonality}  
can also be derived  independently from
the classical addition theorem for spherical Bessel functions
(\cite{NISTDLMF}; Section~10.60(i), \linebreak Equation~(10.60.2))
(see also \cite{AbramowitzStegun}; Equation~10.1.45),
\begin{equation}
\sum_{n=0}^{\infty}
(2n+1) j_n(u)j_n(v) P_n(\cos\alpha)= \frac{\sin w}{w},
\label{sphericalBesseladdition}
\end{equation}
where $w=\sqrt{u^2+v^2-2uv\cos\alpha}.$ 
Setting $\alpha=0$ and using $P_n(1)=1$ yields
\begin{equation}
\sum_{n=0}^{\infty}(2n+1)j_n(u)j_n(v)=\frac{\sin(u-v)}{u-v},
\label{Besselsincidentity}
\end{equation}
where the right-hand side is understood by continuity when $u=v$.

Taking $u=\pi r$ and $v=\pi s,$ with $r,s\in\mathbb Z,$ gives
\begin{equation}
\sum_{n=0}^{\infty}(2n+1)j_n(\pi r)j_n(\pi s)
=\frac{\sin[\pi(r-s)]}{\pi(r-s)}=\delta_{rs},
\end{equation}
which reproduces Equation~\eqref{Besselroworthogonality}.

The diagonal case $u=v=z$ gives the classical completeness identity
\begin{equation}
\sum_{n=0}^{\infty}(2n+1)\,j_n^2(z)=1.
\label{Besselcompletenessgeneral}
\end{equation}

Thus the two orthogonality relations admit complementary classical
interpretations. Equation~\eqref{Besselroworthogonality} can be
obtained independently from the spherical Bessel addition theorem,
whereas Equation~\eqref{discreteBesselorthogonality} follows from the
 Parseval identity applied to the Fourier series of the
Legendre polynomials, as~derived in
Section~\ref{sec:discreteBessel}.

The  interpretation change of basis also provides a direct relation
between the Legendre and Fourier expansion coefficients. Let
\begin{equation}
f(x)=\sum_{n=0}^{\infty}a_nW_n^{a,b}(x)
=\sum_{r\in\mathbb Z} d_r \,e_r(x).
\label{twoexpansions}
\end{equation}
The Fourier coefficients are obtained from the Legendre coefficients
through
\begin{equation}
d_r=\sum_{n=0}^{\infty}U_{rn}a_n
=\sum_{n=0}^{\infty}a_n\sqrt{2n+1}\,(-\ii)^nj_n(\pi r).
\label{atod}
\end{equation}
Conversely,
\begin{equation}
a_n=\sum_{r\in\mathbb Z}\overline{U_{rn}}\,d_r
=\sqrt{2n+1}\,\ii^n\sum_{r\in\mathbb Z}j_n(\pi r)d_r.
\label{dtoa}
\end{equation}

Finally, the~unitarity of the transformation implies
\begin{equation}
\sum_{n=0}^{\infty}|a_n|^2=
\sum_{r\in\mathbb Z}|d_r|^2=\|f\|_{L^2([a,b])}^2.
\label{coefficientParseval}
\end{equation}

The Legendre and Fourier coefficients therefore provide two unitarily
equivalent representations of the same function. The~sampled
spherical Bessel values $j_n(\pi r)$ constitute the kernel of this
change of basis and provide the common structure underlying the two
discrete orthogonality~relations.


\subsection{Physical Interpretation and Possible~Applications}
\label{subsec:physicalapplications}

The extension from a single CSLM to an arbitrary compactly supported
function considerably broadens the range of possible physical
interpretations of the present construction. A~central feature is the
separation between two distinct structures: the local shape of the
elementary function, encoded in its Legendre coefficients, and~the global
geometry of the phase-weighted train, determined by the parameters
$T$, $m$, and~$\phi$. This separation is preserved in Fourier space by
the factorization established in Equation~\eqref{generalizedfactorizatioformula}.

A natural temporal interpretation is provided by coherent pulse trains.
If $x$ is identified with time and $p$ with the angular frequency
$\omega$, then $T$ represents the pulse-repetition period and $\phi$ a
constant phase increment between consecutive pulses. In~this setting, 
the~reciprocal lattice \eqref{reciprocallattice} derived in the preceding sections has the mathematical
structure of a \mbox{frequency comb:}
\begin{equation}
\omega_r=({2\pi r+\phi})/{T}, \qquad  r\in\mathbb Z.
\end{equation}
The translation parameters determine the comb spacing and its uniform
shift, whereas the Fourier transform $\skew{5}\widehat{\widetilde f}$ of the elementary
compactly supported function \eqref{generalBesselexpansion} 
determines the complex amplitudes carried by
the individual spectral lines
~\cite{Udem2002,CundiffYe2003}. The~present construction should therefore
be regarded as an analytically tractable model of coherent pulse trains,
rather than as a detailed description of a particular mode-locked laser
system.

\paragraph{A quantitative finite-train example.}
To make the finite-to-infinite transition explicit, consider the
elementary $n=0$ CSLM supported on $[-1/2,1/2]$, so that $\ell=1$, and~choose
$\, T=2.5. \,$ For this profile,
\begin{equation}
\widehat{\mathbb W_0^{-1/2,1/2}}(p)
=\frac{1}{\sqrt{2\pi}}\, j_0\!\left(\frac{p}{2}\right)
=\frac{1}{\sqrt{2\pi}}\,\frac{\sin(p/2)}{p/2}.
\label{physicalW0FT}
\end{equation}
For the finite train, define the distributionally normalized spectral
intensity
\begin{equation}
I_m^{(\phi)}(p):=\frac{1}{2m+1}
\left| \widehat{\Wtrain_{0,m}^{-1/2,1/2;T,\phi}}(p)\right|^2
=\left| \widehat{\mathbb W_0^{-1/2,1/2}}(p)\right|^2
F_{m,T}^{(\phi)}(p).
\label{physicalnormalizedintensity}
\end{equation}
By the Fej\'er limit of Section~\ref{subsec:infinitelimit}, Equation~\eqref{Fejercomblimit}
\begin{equation}
I_m^{(\phi)}
\xrightarrow[m\to\infty]{\mathcal S'}
\frac{2\pi}{T} \sum_{r\in\mathbb Z}
\left|\widehat{\mathbb W_0^{-1/2,1/2}}(p_r)\right|^2 \delta(p-p_r),
\qquad p_r=\frac{2\pi r+\phi}{T}.
\label{physicalcombintensitylimit}
\end{equation}

We first set $\phi=0$. The~reciprocal-lattice spacing is
\begin{equation}
\Delta p_{\rm RL} = \frac{2\pi}{T} = 2.51327.
\label{physicalRLspacing}
\end{equation}
For a finite train, the~zero-to-zero width of each principal
interference tooth is given by \eqref{toothwidth}.
For $m=1,3,7,$ and $15$, corresponding to $3,7,15,$ and $31$
translated profiles, respectively, one obtains
\[
\begin{array}{c|cccc}
m & 1 & 3 & 7 & 15\\ \hline
2m+1 & 3 & 7 & 15 & 31\\
\Delta p_{\rm tooth}
& 1.67552 & 0.71808 & 0.33510 & 0.16215
\end{array}
\]
showing quantitatively the $1/(2m+1)$ narrowing toward the
reciprocal-lattice~limit.

The convergence can also be quantified through the spectral weight in
the central reciprocal-lattice cell $[-\pi/T,\pi/T]$. For~the same
finite trains,
\[
\begin{array}{c|cccc}
m & 1 & 3 & 7 & 15\\ \hline
\displaystyle
\int_{-\pi/T}^{\pi/T} I_m^{(0)}(p)\,dp
& 0.39502 & 0.39792 & 0.39903 & 0.39953
\end{array}
\]
whereas the limiting Dirac comb assigns to the central line the weight
\begin{equation}
\frac{2\pi}{T}
\left|\widehat{\mathbb W_0^{-1/2,1/2}}(0) \right|^2
=\frac{1}{T}
= 0.40000.
\label{physicalcentralweight}
\end{equation}

The effect of the phase increment is independent of this finite-size
narrowing. Keeping $m=7$ and $T=2.5$ fixed and changing $\phi$ from $0$
to $0.8$ shifts every reciprocal-lattice \mbox{point by}
\begin{equation}
\Delta p_\phi
=\frac{\phi}{T}
= 0.32,
\label{physicalphaseshift}
\end{equation}
while the spacing $2\pi/T$ remains unchanged. Thus the central point
moves from $p_0=0$ to $p_0=0.32$. Since the elementary spectral envelope
itself is not translated, the~limiting weights are sampled at the shifted
positions. In~particular, the~central-line weight changes from $0.40000$
to
\[
\frac{2\pi}{T}
\left|\widehat{\mathbb W_0^{-1/2,1/2}}(0.32) \right|^2
= \frac{1}{T}j_0^2(0.16) \simeq 0.39660.
\]

\begin{figure}[H]
\centering
\includegraphics[width=\textwidth]{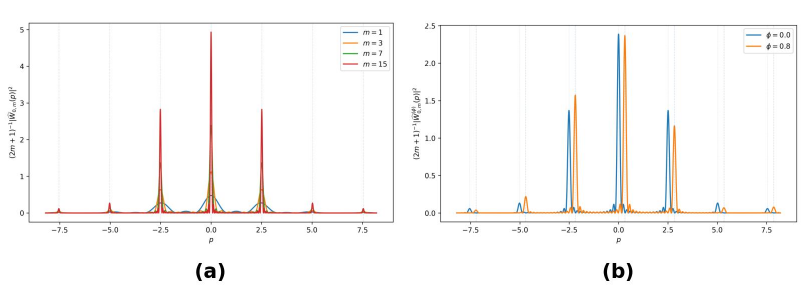}
\caption{Quantitative 
 finite-train approach to the reciprocal-lattice
spectrum for the $n=0$ CSLM with $\ell=1$ and $T=2.5$.
Panel (\textbf{a}) compares the normalized spectral intensity for increasing
numbers $2m+1$ of translated profiles at $\phi=0$, showing the
progressive narrowing around the reciprocal-lattice positions.
Panel (\textbf{b}) compares $\phi=0$ and $\phi=0.8$ at fixed $m=7$, showing the
predicted uniform shift $\phi/T=0.32$ without changing the lattice
spacing.}
\label{fig:quantitativefiniteexample}
\end{figure}

Figure~\ref{fig:quantitativefiniteexample} displays both effects:
the progressive narrowing as the number of translated profiles increases
and the rigid reciprocal-lattice shift produced by the phase~increment.

The Legendre expansion introduces an additional degree of flexibility.
For a truncated function $f_N(x)$ \eqref{truncatedlegendre}
the expansion coefficients $a_n$ provide a finite set of parameters for shaping
the single-function spectrum without altering the reciprocal
lattice. As~shown in Section~\ref{subsec:spectraldesign}, selected
spectral amplitudes may be suppressed or assigned prescribed values,
subject to the solvability of the corresponding finite linear system.
Thus, within~the present factorized model, the~local waveform and the
global repetition structure can be adjusted~separately.

A complementary spatial interpretation arises when $x$ is regarded as a
spatial coordinate and $p$ as the corresponding spatial frequency. In~a
one-dimensional scalar-wave setting, the~zero-extended function $\widetilde f$ may
represent an aperture function, a~localized radiating element, or~another
elementary wave function, while its translated copies form a regularly
spaced coherent array. The~factor $\skew{5}\widehat{\widetilde f}(p)$ then plays the role
of the single-element diffraction or radiation function, whereas
$D_{m,T}^{(\phi)}(p)$ describes the interference produced by the array
geometry. The~same mathematical factorization is therefore relevant to
diffraction gratings, phased arrays, and~related coherent-wave~systems.

A further connection arises with the Bloch--Floquet description of
periodic quantum and wave systems. The~translation-character relation
$\mathcal T_T \mathcal W_{n,\infty}^{a,b;T,\phi}=
e^{\ii\phi}\,\mathcal W_{n,\infty}^{a,b;T,\phi}$
has the same kinematic form as the Bloch condition
\begin{equation}
\psi(x+T)=e^{\ii\kappa T}\psi(x).
\end{equation}
Identifying $\,\phi \equiv \kappa T \pmod{2\pi},\,$ 
the reciprocal-lattice points \eqref{reciprocallattice} become
\begin{equation}
p_r=\kappa+\frac{2\pi r}{T}\,,\qquad r\in\mathbb Z.
\end{equation}
The Fourier components therefore consist of a fixed quasimomentum shifted
by reciprocal-lattice vectors, as~in the standard Bloch--Floquet
representation of periodic systems~\cite{AshcroftMermin1976,Kuchment1993}. This
correspondence is purely kinematic: the present construction does not
assume a particular periodic Hamiltonian or wave equation, and~therefore
no band structure is implied by the translation symmetry~alone.

A closely related interpretation is provided by diffraction from finite
periodic media. In~a one-dimensional crystallographic analog, $\widetilde f$
may be regarded as the scattering function of an elementary cell, while
its translated copies generate a finite lattice. The~factorization
$\,\widehat{\mathcal P_{m,T}^{(\phi)}\widetilde f}(p)=\skew{5}\widehat{\widetilde f}(p)\,
D_{m,T}^{(\phi)}(p)\,$  \eqref{generalfactorizatioformula}
then separates the contribution of the elementary cell from the
interference generated by the finite lattice. The~first factor plays the
role of a single-cell form factor, whereas the second describes the
finite-size lattice~interference.

As the number of cells increases, the~lattice contribution becomes
progressively concentrated on the reciprocal lattice, while the
amplitudes at its points remain weighted by the Fourier transform
$\skew{5}\widehat{\widetilde f}(p_r)$ of the elementary cell \eqref{generalcombweights}. 
For $\phi=0$, this is the
one-dimensional analog of the standard separation in crystalline
diffraction between the elementary-cell form factor and the reciprocal
lattice contribution~\cite{CullityStock2001}. Moreover, finite $m$
provides an explicit description of the finite-size broadening of the
reciprocal-lattice peaks through the zero-to-zero width derived in
Equation~\eqref{toothwidth}. Increasing the number $2m+1$ of cells
therefore sharpens the diffraction peaks without changing their
reciprocal~spacing.

The Legendre representation is particularly convenient in all these
settings because it provides a systematic hierarchy of compactly
supported functions while retaining an explicit analytic representation
of their Fourier transforms in terms of spherical Bessel functions.
Increasing the truncation order $N$ enlarges the family of admissible
local functions, whereas the analytic form of the translation factor
remains~unchanged.

The resulting framework therefore provides a simple analytic setting in
which local function shaping and global translation geometry can be
studied separately. The~translation structure determines the reciprocal
lattice, while the Legendre coefficients control the distribution of
spectral amplitude over that lattice. Depending on the physical
interpretation, the~same mathematical separation may describe coherent
pulse trains and frequency combs, coherent wave arrays,
Bloch--Floquet-type translation symmetry, or~finite-lattice~diffraction.


\section{Discussion and~Conclusions}
\label{sec:discussion}

The results developed in this work provide a unified Fourier and symmetry
description of finite and infinite phase-weighted trains generated by
compactly supported functions. The~compactly supported Legendre modes
(CSLMs) $\mathbb{W}_n^{a,b}$ are particularly convenient elementary
functions because their Fourier transforms are given exactly in terms of
spherical Bessel functions. More generally, the~Legendre expansion of an
arbitrary $f\in L^2([a,b])$ leads, after~zero extension
$\widetilde f=\mathcal E_{[a,b]}f$, to~a spherical Bessel representation of its
Fourier transform. The~Legendre--Bessel correspondence is therefore not
restricted to individual modes, but~provides a systematic representation
of general compactly supported~functions.

A second structure arises when the elementary function is repeated by
translations. For~a finite phase-weighted train, the~Fourier transform
factorizes into the Fourier function of the elementary function and the
shifted Dirichlet factor,
$\widehat{\mathcal P_{m,T}^{(\phi)}\skew{5}\widetilde f}(p)
=\skew{5}\widehat{\widetilde f}(p)\,D_{m,T}^{(\phi)}(p)$.
This factorization separates the local spectral properties of the
elementary function from the global interference generated by the
translation geometry. At~the intensity level, the~corresponding
normalized squared Dirichlet factor is the shifted Fej\'er~kernel.

The translation parameters have distinct and transparent roles. 
The~spacing $T$ fixes the reciprocal-lattice separation $2\pi/T$, the~number
$2m+1$ of translated copies controls the finite-size narrowing of the
spectral peaks, and~the phase increment $\phi$ produces a uniform shift
$\phi/T$ of the reciprocal lattice. Accordingly, the~spectral maxima \eqref{combpositions} are
located at $\, p_r=({2\pi r+\phi})/{T},\; r\in\mathbb Z,\,$ 
so that neighboring peaks are separated by $2\pi/T$ and the whole lattice
is shifted by $\phi/T$ relative to the case of $\phi=0$. Around each
reciprocal-lattice point $p_r$, the~zero-to-zero width of the central lobe  
of the corresponding finite-train spectral peak is
$\Delta p_{\mathrm{tooth}}={4\pi}/[{(2m+1)T}]$. Thus reciprocal-lattice geometry 
and elementary-function shaping are controlled by different parts of the~construction.

The infinite-train limit gives this separation a direct symmetry
interpretation. The~infinite phase-weighted train transforms under a
translation by one lattice spacing according to
$\mathcal T_T\mathcal W_{n,\infty}^{a,b;T,\phi}
=e^{\ii\phi}\mathcal W_{n,\infty}^{a,b;T,\phi}
$ and therefore restricts the spectral support to the shifted reciprocal
lattice $\{p_r=(2\pi r+\phi)/T\}_{r\in \mathbb Z}$. The~discrete translation symmetry fixes
the allowed spectral positions, whereas the Fourier transform of the
elementary function determines the amplitudes carried by those positions.
The Dirichlet and Fej\'er limits provide complementary descriptions of the emergence 
of this reciprocal Dirac comb at the amplitude and intensity~levels.

The comparison between finite and infinite trains also clarifies how the
exact translation symmetry emerges. A~finite train does not satisfy the
translation-character relation exactly: its defect consists of two
boundary terms, one entering at one end of the translated train and one
lost at the other. As~the number of profiles increases, these boundary terms
move toward opposite infinities and leave every fixed compact region.
The exact discrete translation symmetry of the infinite train is therefore
recovered locally from the finite-train~construction.

A particularly transparent specialization occurs for
$T=\ell$ and $\phi=0$.
The reciprocal-lattice sampling points then coincide with the natural
Fourier-series lattice of $[a,b]$, and~$U_{rn}=\sqrt{2n+1}\,(-\ii)^n j_n(\pi r)$
are the matrix elements of the unitary transformation between the
normalized Legendre basis and the centered Fourier basis of
$L^2([a,b])$. The~two discrete spherical Bessel orthogonality relations
obtained above are therefore the column and row orthogonality
conditions of the same unitary matrix. This interpretation places the
sampling identities, Parseval's relation, and~the spherical Bessel
addition theorem within a common Hilbert space~framework.

The extension to arbitrary compactly supported functions also suggests a
natural spectral-design problem. For~a truncated Legendre expansion, 
the~coefficients $a_n$ provide adjustable parameters for the values of
$\skew{5}\widehat{\widetilde f}$ sampled on the reciprocal lattice. Selected spectral
lines may therefore be suppressed or assigned prescribed complex
amplitudes through a finite linear system, subject to the rank of the
corresponding spherical Bessel sampling matrix. Changing the Legendre
coefficients modifies the spectral weights without altering the
reciprocal lattice itself, which remains determined by $T$ and $\phi$.
This provides an explicit separation between local function design and
global translation~geometry.

The same mathematical structure admits several physical interpretations.
In the temporal setting it provides an analytically tractable model of
coherent pulse trains and frequency-comb-like spectra
~\cite{Udem2002,CundiffYe2003}. In~spatial settings,
$\,\skew{5}\widehat{\widetilde f}(p)\,$ may be interpreted as a single-element diffraction or
radiation function, while $D_{m,T}^{(\phi)}(p)$ describes the interference
generated by a finite coherent array. The~translation-character relation
also has the kinematic form of a Bloch--Floquet condition: if $\kappa$
denotes a quasimomentum, the~identification
$\,\phi\equiv\kappa T \pmod{2\pi}\,$ gives
$\, p_r=\kappa+{2\pi r}/{T},\;r\in \mathbb Z.\,$ 
Likewise, the~finite-train factorization parallels the standard
separation between an elementary-cell form factor and a lattice
interference factor in finite crystalline diffraction
~\cite{AshcroftMermin1976,CullityStock2001}. These correspondences concern
the Fourier and translation structure itself and do not require the
functions to arise from a particular dynamical~model.

Overall, the~framework connects compact support, Legendre expansions,
spherical Bessel functions, finite-train interference, discrete
translation symmetry, reciprocal-lattice sampling, and~spectral design
within a single construction. The~CSLMs provide analytically tractable
elementary building blocks, while the extension to arbitrary
$f\in L^2([a,b])$ shows that the same structure persists for general
compactly supported functions. Possible extensions include
higher-dimensional translation lattices, other compactly supported
orthogonal systems, and~systematic optimization of the Legendre
coefficients under prescribed spectral~constraints.

\section*{Funding}
M.A.O. is supported by the research grant  PID2023-149560NBC21
financed by \\ MICIU/AEI/10.13039/501100011033 of
Spain. This article/publication is based upon work from
COST Action CaLISTA CA21109 supported by COST
(European Cooperation in Science and Technology).

\section*{Acknowledgments}This study is dedicated to Jean-Pierre Gazeau on the occasion of his 80th birthday, in~recognition of his remarkable 
contributions to mathematical physics and of the generosity, openness, and~enthusiasm that have characterized his scientific life. 
The authors are especially pleased to celebrate the friendship they share with Jean-Pierre and the 
many enriching exchanges that have accompanied it over the~years.


\appendix

\section{Explicit Polynomial--Trigonometric Representation of Spherical Bessel~Functions}
\label{app:poly-Bessel}

For reference, we collect the explicit polynomials entering
Equation~\eqref{Besselpolytrig}. The~formulas below provide a convenient
rearrangement of the standard finite polynomial--trigonometric
representations of the spherical Bessel functions; see
\cite{NISTDLMF}, Section~10.49, \mbox{Equations~(10.49.1)--(10.49.3).}
Separating even and odd orders avoids the use of floor functions and
makes the endpoints of the finite sums~explicit.

For even order $n=2s$, with~$s=0,1,2,\ldots$, one has
\begin{equation}
A_{2s}(x)=\sum_{k=0}^{s}(-1)^{s+k}
\frac{(2s+2k)!} {2^{2k}(2k)!(2s-2k)!}\, x^{2s-2k},
\label{Aeven}
\end{equation}
and
\begin{equation}
B_{2s}(x)=\sum_{k=0}^{s-1}(-1)^{s+k}
\frac{(2s+2k+1)!}{2^{2k+1}(2k+1)!(2s-2k-1)!}\, x^{2s-2k-1}.
\label{Beven}
\end{equation}
For $s=0$, the~sum in Equation~\eqref{Beven} is empty, so that $B_0(x)=0$.

For odd order $n=2s+1$, with~$s=0,1,2,\ldots$, one has
\begin{equation}
A_{2s+1}(x)=\sum_{k=0}^{s}(-1)^{s+k}\frac{(2s+2k+2)!}
{2^{2k+1}(2k+1)!(2s-2k)!}\,x^{2s-2k},
\label{Aodd}
\end{equation}
and
\begin{equation}
B_{2s+1}(x)=\sum_{k=0}^{s}(-1)^{s+k+1}\frac{(2s+2k+1)!}
{2^{2k}(2k)!(2s+1-2k)!}\,x^{2s+1-2k}.
\label{Bodd}
\end{equation}

These expressions make the parity properties immediate:
\begin{equation}
A_n(-x)=A_n(x),\qquad  B_n(-x)=-B_n(x).
\label{ABparity}
\end{equation}
Accordingly,
\begin{equation}
j_n(x)=\frac{A_n(x)\sin x+B_n(x)\cos x}{x^{n+1}},
\qquad  x\neq0,
\label{Besselpolytrigapp}
\end{equation}
in agreement with Equation~\eqref{Besselpolytrig}. Although~the
right-hand side appears singular at $x=0$, the~singularity is removable.
Its continuous extension gives
\begin{equation}
j_0(0)=1,  \qquad   j_n(0)=0,  \qquad  n\geq1.
\label{Besselatzero}
\end{equation}

The first few polynomials are
\begin{align}
&A_0(x)=1,  &&B_0(x)=0, \nonumber \\ 
&A_1(x)=1,  &&B_1(x)=-x, \nonumber \\
&A_2(x)=3-x^2,  &&B_2(x)=-3x,  \nonumber \\
&A_3(x)=15-6x^2,  &&B_3(x)=x^3-15x. \nonumber
\end{align}
They reproduce the familiar expressions
\begin{align}
j_0(x)&=\frac{\sin x}{x},  \nonumber \\
j_1(x) &= \frac{\sin x-x\cos x}{x^2},  \nonumber \\
j_2(x)&= \frac{(3-x^2)\sin x-3x\cos x}{x^3},  \nonumber \\
j_3(x)&=\frac{(15-6x^2)\sin x+(x^3-15x)\cos x}{x^4}, \nonumber
\end{align}
and therefore provide direct low-order checks of
Equations~\eqref{Aeven}--\eqref{Bodd}.

The polynomials also satisfy the recurrence relations
\begin{equation}
A_{n+1}(x) =
(2n+1)A_n(x)-x^2A_{n-1}(x), 
\label{Arecurrence}
\end{equation}
and
\begin{equation}
B_{n+1}(x)=(2n+1)B_n(x)-x^2B_{n-1}(x),
\label{Brecurrence}
\end{equation}
with initial values
$A_0(x)=1,\;  A_1(x)=1,\; B_0(x)=0,\; B_1(x)=-x$. 
These recurrences provide an alternative way of generating the
polynomial pairs $(A_n,B_n)$ and a useful consistency check on the
explicit finite sums~above.

For the CSLM Fourier transform, substituting $x=\ell p/{2}$
into Equation~\eqref{Besselpolytrig} yields the
polynomial--trigonometric representation
given in Equation~\eqref{FTWbbpolytrig}.

When consecutive profiles are adjacent, $T=\ell$ and  $\phi=0,$
the reciprocal-lattice sampling points \eqref{combpositions} are
$p_r={2\pi r}/{\ell},\;  r\in\mathbb Z,$
and hence
${\ell p_r}/{2}=\pi r$. For~$r\neq0$, $\sin(\pi r)=0,\;\cos(\pi r)=(-1)^r$,
so that Equation~\eqref{Besselpolytrig} reduces to
\begin{equation}
j_n(\pi r)=\frac{(-1)^r B_n(\pi r)}{(\pi r)^{n+1}},
\qquad  r\in\mathbb Z\setminus\{0\}.
\label{Besselintegersamplesapp}
\end{equation}
This agrees with Equation~\eqref{Besselintegersamples} and shows that
all nonzero reciprocal-lattice samples can be evaluated through the
finite polynomial $B_n$ at integer multiples of $\pi$. The~zero-frequency sample must be treated separately and is
$j_n(0)=\delta_{n0}$. 


\end{document}